\documentclass[twocolumn,tighten,times]{aastex701}
\usepackage{hyperref}
\usepackage{amsmath}
\usepackage{CJK}

\newcommand{\msun}{\ensuremath{M_\sun}}

\newcommand{\tpb}{\ensuremath{t_{\rm pb}}}

\newcommand{\nue}{\ensuremath{\nu_{e}}}
\newcommand{\nuebar}{\ensuremath{\bar \nu_e}}
\newcommand{\numt}{\ensuremath{\nu_{\mu\tau}}}
\newcommand{\numtbar}{\ensuremath{\bar \nu_{\mu\tau}}}

\newcommand{\Ye}{\ensuremath{Y_{\rm e}}}

\newcommand{\Ediag}{\ensuremath{E^{+}}}

\newcommand{\Ediagov}{\ensuremath{E^{+}_{\rm ov}}}

\newcommand{\kbbar}{\ensuremath{\rm k_B \; baryon^{-1}}}

\newcommand{\isotope}[2]{\ensuremath{\mathrm {^{#2}#1}}}
\newcommand{\gcc}{\ensuremath{{\mbox{g~cm}}^{-3}}}

\newcommand{\Template}{\texttt{Template}}
\newcommand{\SiI}{\texttt{Si1}}
\newcommand{\SiII}{\texttt{Si2}}
\newcommand{\SiIII}{\texttt{Si3}}
\newcommand{\chimera}{{\sc Chimera}}
\defcitealias{DaJoHe19}{DJH19}

\newcommand{\UTphys}{Department of Physics and Astronomy, University of Tennessee, Knoxville, TN 37996-1200, USA}
\newcommand{\ORNLphys}{Physics Division, Oak Ridge National Laboratory, P.O. Box 2008, Oak Ridge, TN 37831-6354, USA}

\newcommand{\FAU}{Department of Physics, Florida Atlantic University, 777 Glades Road, Boca Raton, FL 33431-0991, USA}

\begin{document}

\title{Same Mass, Different Explosions: Understanding the Progenitor-Supernova Connection through the Simulation of the Explosion of Four 25 Solar Mass Progenitors}

\author[orcid=0000-0002-4534-0979,sname='Zhang']{Zhendong Zhang\begin{CJK*}{UTF8}{gbsn}(张震东)\end{CJK*}}
\affiliation{\UTphys}
\email[show]{zzhan119@vols.utk.edu} 
\correspondingauthor{Zhendong Zhang}

\author[orcid=0000-0002-9481-9126,sname='Hix']{W. Raphael Hix} 
\affiliation{\ORNLphys}
\affiliation{\UTphys}
\email{raph@utk.edu}

\author[orcid=0000-0002-5231-0532,sname=Lentz]{Eric J. Lentz}
\affiliation{\UTphys}
\affiliation{\ORNLphys}
\email{elentz@utk.edu}

\author[orcid=0000-0003-0999-5297,sname=Bruenn]{Stephen W. Bruenn}
\affiliation{\FAU}
\email{bruenn@fau.edu}

\begin{abstract}

Core-collapse supernovae are the violent deaths of massive stars. Their explosion properties are determined by their progenitor stars' evolutionary histories; however, understanding the progenitor-supernova connection remains a long-standing problem in supernova research. In this research, we compare supernova simulations for four 25 $\rm M_{\odot}$, solar metallicity progenitors with different stellar structures caused by different strength of convective boundary mixing during their last stellar evolution phase, i.e., the Si-burning phase. The expectation is to see the differences in explosions and understand their connection with the progenitor's structure. Our results show four successful 2D explosions, and that these identical ZAMS mass progenitors with different structures lead to significantly different supernova explosions. We find that different masses of the iron core, attributed to differences in the progenitor silicon burning time, due to the different growth rate of the iron core, correlate with the masses of the proto-neutron stars. We also find that the shock crossing the boundary between the iron core and the silicon shell alters the entropy and neutrino heating pattern behind the shock, seeds convection, and shows evidence of a connection with the timing of shock revival. Our further analysis of multi-dimensional processes confirms that convection is essential for the revival of the shock and the successful explosion for these models, and accretion events with stochasticity will alter the neutrino heating rate and modify the explosion energy pattern in these models, in ways that are independent of the stellar structure.

\end{abstract}



\section{Introduction}

A massive star ($  > 9$ ~\msun) can end its life as a violent explosion called a core-collapse supernova (CCSN) and give birth to a neutron star, as first proposed by \cite{BaZw34a,BaZw34b}. The long history of supernova observations has shown that, for CCSNe, their observable physical properties, including the explosion energy, light curve evolution, geometric shape, and nucleosynthesis yields, vary significantly between different events \citep[][]{NoToUm06, Ga17}. There have been extensive investigations into energy sources for CCSN explosions and light curves including neutrino heating \citep{CoWh66,BeWi85}; magnetar spin-down \citep{KaBi10,Wo10,KaMeBi16,YuZhLi17,ZhYuLi22}; black-hole accretion \citep{BlZn77, MaWo99, MoMuCh19}; radioactive decay \citep{Ar82,Na94,JeFrKo11}; and ejecta--CSM interaction \citep{Ch82c,ChIr11}.
CCSN mechanisms that have been explored include the neutrino mechanism \citep{CoWh66,BaCoKa85}, magnetorotational mechanism \citep{ArBiMo05,ReObAl23}, and jittering jets \citep{PaSo11}.

An important facet of understanding supernova variations is examination of the supernova--progenitor connection \citep[e.g.][]{SuErWo16,MuHeLi16}. Over recent decades, it has been recognized that there is a connection between the zero-age main sequence (ZAMS) masses of the progenitor stars and the explosion properties \citep{HeFrWo03,NoToUm06,ErJaWo16}. For example, the progenitor masses are associated with different types of supernovae \citep{Smar09}, the kinetic energy, and the mass of the synthesized \isotope{Ni}{56}, reflected by the peak luminosity of these CCSNe \citep{Ar82, NoToUm06}. The mass of the progenitor also contributes to determining whether it collapses as a traditional CCSN, an electron capture supernova (ECSN) for the low-mass end (8--9 \msun) \citep{JoHiNo13,MoToLa14,JoHiNo14}, or a failed supernova that creates a black hole \citep{Ko14,SuErWo16}.
es

More recent research has revealed that the effect of the ZAMS mass on the explosion is not monotonic \citep{NoToUm06,UgJaMa12,ErJaWo16,SuWoHe18,BoRo26}. For example, \cite{SuWoHe18}, using more than 4000 progenitor models, showed that for a relevant mass range of progenitors, the star's pre-explosion structures showed different branches with ZAMS mass, and the outcome depended more on its late-time stellar evolution than on its initial mass. \cite{BrSiLe23} ran 2D explosion simulations for two nearly equal-mass stars from this set: 15.78 \msun\ and 15.79~\msun\ progenitors that should be visually indistinguishable, but have different pre-supernova structures due to their different late-time evolution. These differences led to 4$\times$ larger explosion energy and 2$\times$ more ejected mass for the 15.79~\msun\ progenitor.

Other factors, such as metallicity and rotation \citep{SuJaMe18,PeAnLy23,LiRoCh24}, also affect the structure of the progenitor and thereby influence the CCSN explosion. \cite{DaJoHe19} (hereafter referred to as \citetalias{DaJoHe19}) studied the effect of convective boundary mixing (CBM) on stellar evolution through a series of 1D simulations employing the Modules for Experiments in Stellar Astrophysics (MESA) stellar evolution code for solar-metallicity, non-rotating 25~\msun\ progenitors. 
\citetalias{DaJoHe19} found that, for the same-mass progenitors, changing the strength of CBM can have a significant impact on the final stages of stellar evolution, resulting in different stellar structures before collapse. 
Thus uncertainties in convective boundary mixing imply uncertainties in the interior stellar structure, which have the potential to impact the subsequent supernova. 

For CCSN modeling, the results of \citetalias{DaJoHe19}, same-mass progenitors with significantly different interior progenitor structures, provide a unique laboratory to isolate the effects of overall progenitor mass from the details of the innermost structure of the star. One can then study how these different stellar structures, for the same progenitor mass, alter the explosion properties, and build a better understanding of the links between milestones in the progress of the CCSN and the different progenitor features.

The structure of the article is as follows: We discuss the details of the progenitors in Section \ref{sec:progenitor} and introduce the simulation setup in Section \ref{sec:setup}. In Section \ref{sec:Results}, we present the simulation results for these progenitor models, and discuss the physical processes that shape the explosion evolution. Finally, we present the conclusions in Section \ref{sec:conclusion}.

\section{Progenitor Models} \label{sec:progenitor}

We chose four progenitor models from the Si-series labeled as \Template, \SiI, \SiII, and \SiIII\ in \citetalias{DaJoHe19}, models that were identical at the end of the oxygen core burning and have the most straightforward structural differences. 
We ran a series of 2D supernova simulations for roughly 2 s after bounce to study the explosion of these same mass progenitors, as the supernova explosion is intrinsically affected by multi-dimensional processes like the neutrino-driven convection and the accretion on to the proto-neutron star (PNS).

The \citetalias{DaJoHe19} progenitors are all solar-metallicity, non-rotating, 25 \msun\ stars, simulated by MESA in 1D to the pre-collapse phase. 
The 10 models in \citetalias{DaJoHe19} are differentiated by setting different CBM conditions by changing the value of a free parameter $f_{\rm CBM}$ that regulates the diffusion coefficient, $D_{\mathrm{CBM}}$, across the convective boundary:
\begin{equation}
	D_{\mathrm{CBM}}(r)=D\left(r_0\right) \exp \left\{\frac{-2\left|r-r_0\right|}{f_{\mathrm{CBM}} H_{P}\left(r_0\right)}\right\},
\end{equation}
where $r_{0}$ is the convective boundary radius, $D \rm (r_0)$ is the diffusion coefficient at the convective boundary, and the pressure scale height is represented by $H_{P} = dr/{d\ln}  P$  \citep[for details of CBM, see][and the references there in]{DaJoHe19,AnJeLe22}. 
The models are grouped into series (C, ONe, Si), named after the first core burning phase for which the altered value of $f_{\rm CBM}$ is used.
The \Template\ model is the base for all three series.

\begin{deluxetable}{lcccc}[t]
\tablecaption{Progenitor Properties} \label{tab:progenitor}

\tablehead{\colhead{Parameter} & \colhead{\Template} & \colhead{\SiI} & \colhead{\SiII} & \colhead{\SiIII}   } 

\startdata
        $f_{\rm CBM,Si}$
            & 0.002 & 0.012 & 0.022 & 0.032 \\
        $M_{\rm Fe}^{\rm psn}$ (\msun)
            & 1.68 & 1.62 & 1.55 & 1.45 \\
        $M_{\rm Si}^{\rm psn}\ (\msun)$
            & 1.97 & 1.93 & 1.91 & 1.82 \\
    (\citetalias{DaJoHe19})
            &      & (1.80) &  &  (1.68) \\
        $M_{\rm ONe}^{\rm psn}\ (\msun)$
            & 2.33 & 2.20 & 2.02 & 1.82
\enddata
\tablecomments{See text for definitions. $M\rm_{Si}^{psn}$ values from \citetalias{DaJoHe19} that are different than our values are shown in parentheses.}

\end{deluxetable}

 \begin{figure}[htbp]

 	\fig{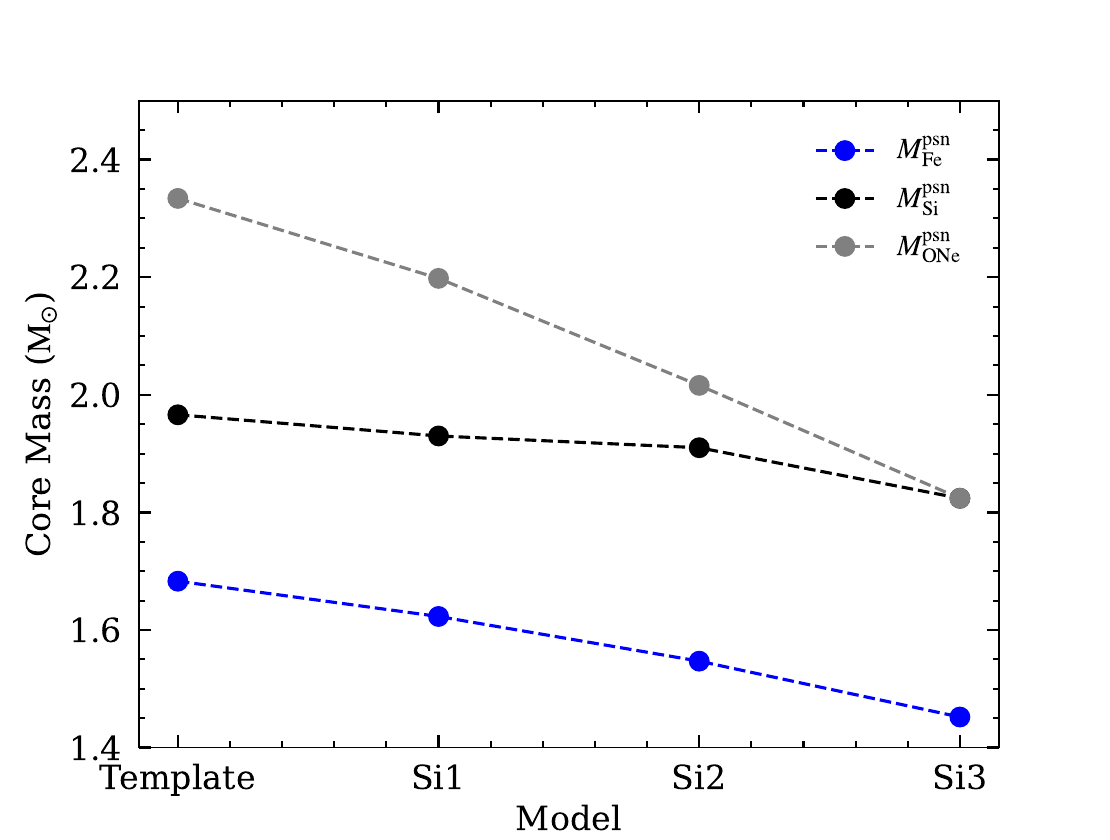}{\columnwidth}{}

 	\caption{Core and shell masses of progenitor models. $M\rm_{Fe}^{psn}$, $M\rm_{Si}^{psn}$, and $M\rm_{ONe}^{psn}$ represent the outer edges of the iron core, silicon shell, and oxygen/neon shell. Shared point for $M\rm_{Si}^{psn}$ and $M\rm_{ONe}^{psn}$ of the \SiIII\ progenitor is due to the lack of a significant change in \Ye\ or entropy for  \SiIII\ progenitor at the Si/ONe boundary. (See Figure \ref{fig:ProgEnYe} for detailed composition structures.) }
 	\label{fig:Progenitor}
 \end{figure}

In \citetalias{DaJoHe19}, the $f_{\rm CBM}$ of the \Template\ model is set to be 0.002 at all of its metal-burning convection zones after the end of the He-burning phase. 
For the other three Si-series models considered here, $f_{\rm CBM}$ was changed at the end of oxygen shell burning, i.e., just before core silicon burning starts. 
The corresponding $f_{\rm CBM}$ for \SiI, \SiII, and \SiIII\ are 0.012, 0.022, 0.032, where a larger $f_{\rm CBM}$ corresponds to a stronger CBM effect.  
A brief summary of the variations between the pre-collapse progenitor structures, represented by the masses of the elemental cores, $M\rm_{Fe}^{psn}$, $M\rm_{Si}^{psn}$, $M\rm_{ONe}^{psn}$, representing the outer Fe core, Si shell, and ONe shell masses at collapse, is shown in Table \ref{tab:progenitor} and Figure \ref{fig:Progenitor}. 
For shell structures, it is customary to label their outer boundaries by the disappearance of the fuel from the previous burning stage (e.g., for the Si shell, the extinction of oxygen). \citetalias{DaJoHe19} follows this practice, with the mass fraction of 0.01 determining the edges of the shell. 

 \begin{figure*}[htbp]
    \gridline{
        \fig{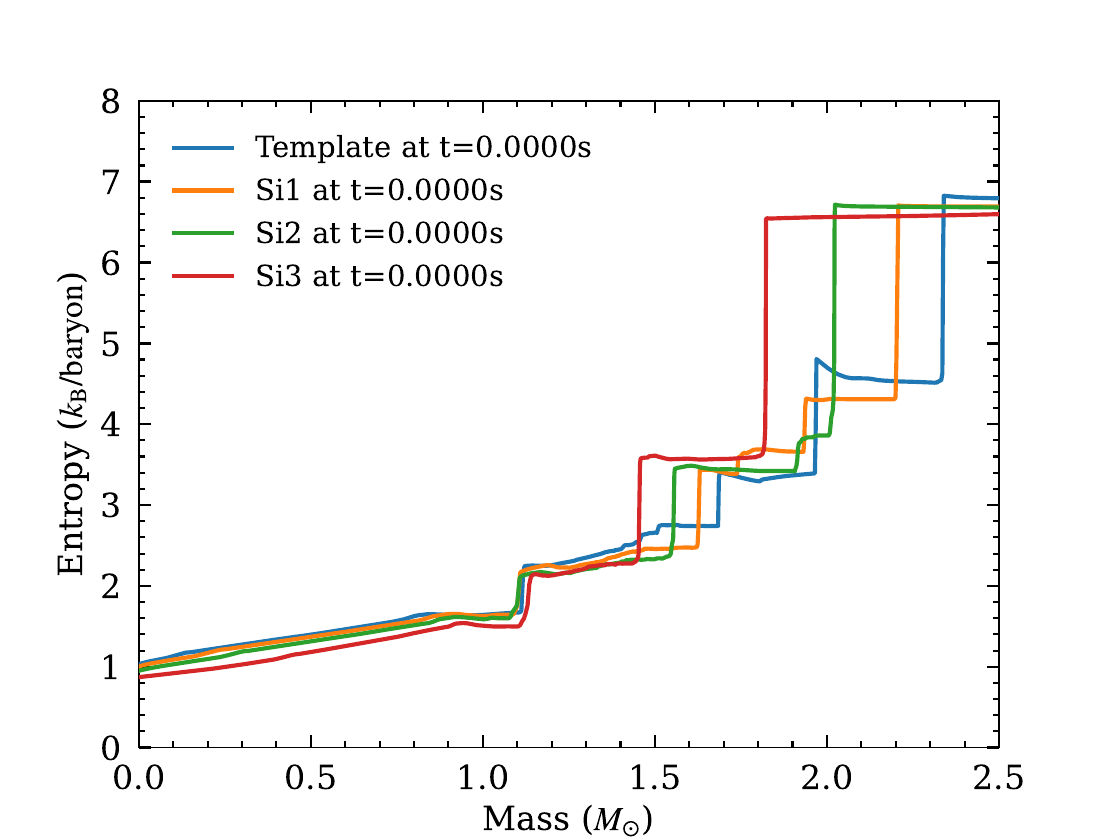}{\columnwidth}{(a)}
        \fig{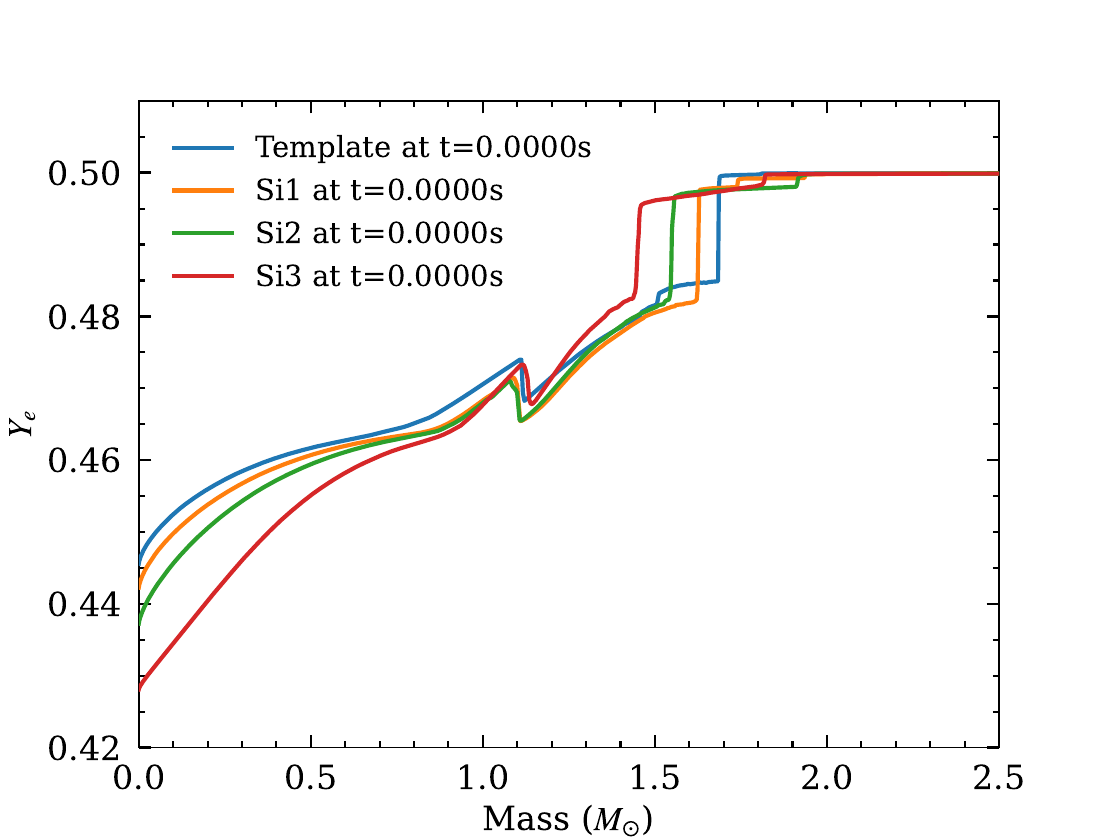}{\columnwidth}{(b)}
    }
 	\caption{Initial entropy (a) and electron fraction (\Ye, b) distribution for progenitors. Jumps at 1.1~\msun\ represent the outer boundary of the Si core burning phase.  \citep[See Figure 10 in][]{DaJoHe19}. The other entropy and \Ye\ jumps are discussed in Section \ref{sec:progenitor} and used as the criterion here to differentiate elemental shells.}
 	\label{fig:ProgEnYe}
 \end{figure*}

 \begin{figure*}
    \gridline{
      \fig{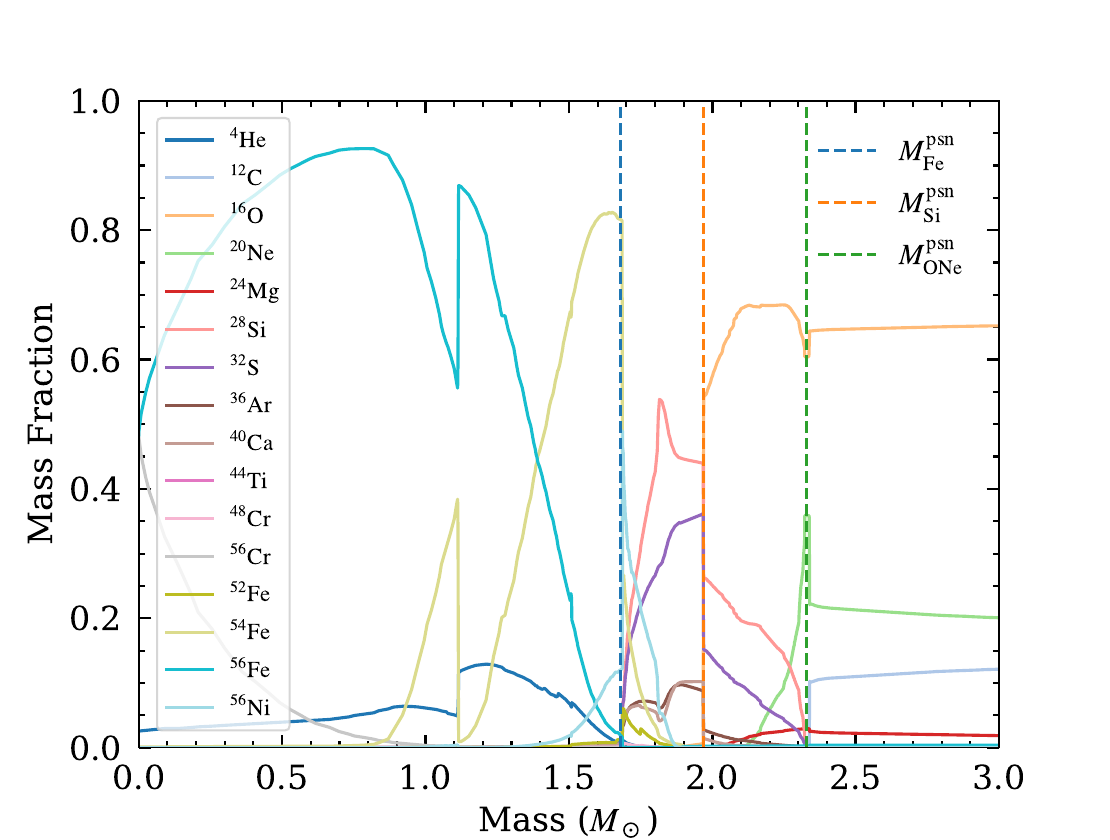}{\columnwidth}{\Template}
      \fig{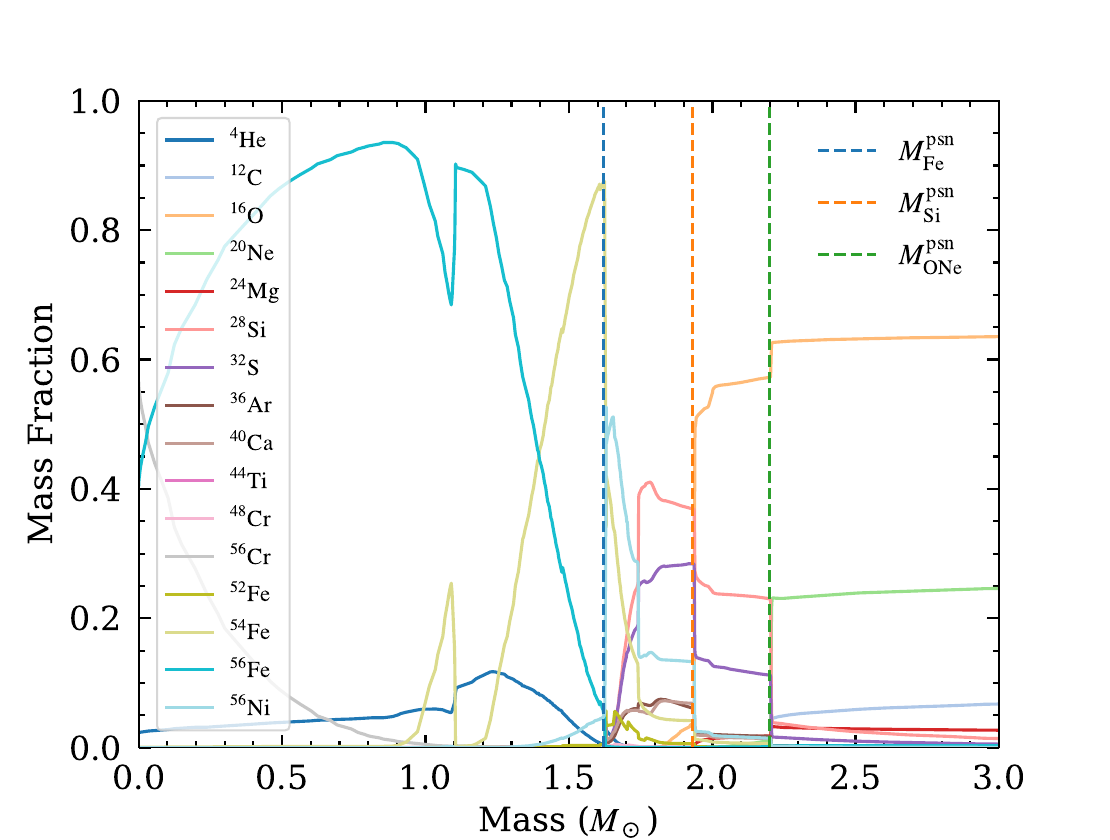}{\columnwidth}{\SiI}
      }
    \gridline{
      \fig{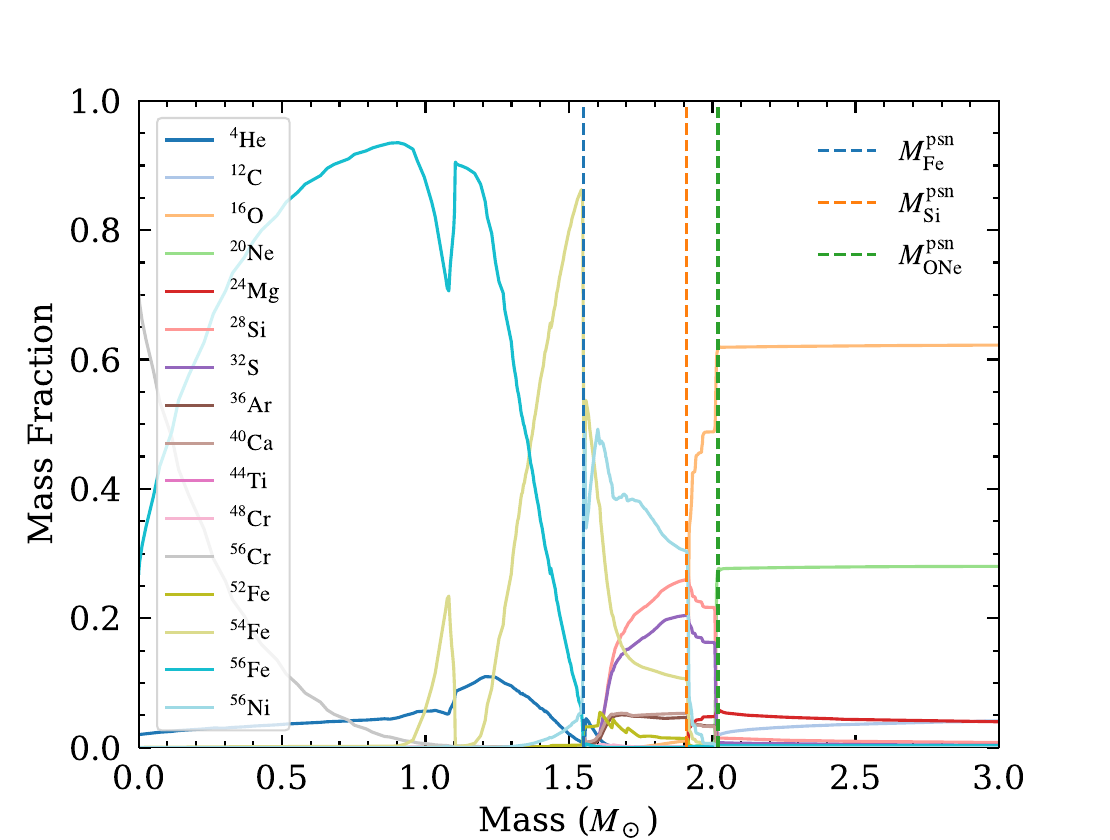}{\columnwidth}{\SiII}
      \fig{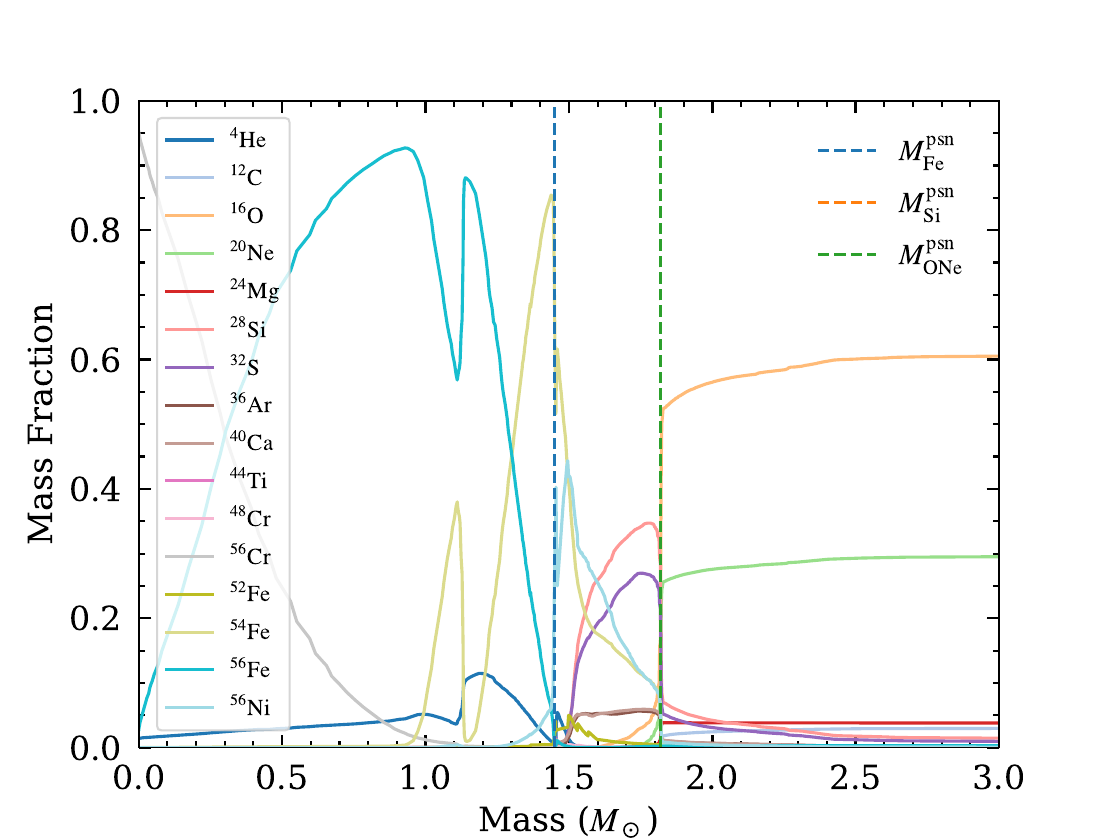}{\columnwidth}{\SiIII}
    }
    \caption{Progenitor composition structure for models used in theses simulations. Vertical dashed lines represent the shell edges defined in text. }
 	\label{fig:ProgStruc}
 \end{figure*}

Because we are interested in the impact of the structure of the progenitor on the supernova dynamics, we instead redefine the shell boundaries in the progenitor by sharp changes in entropy and/or electron fraction, \Ye, (Figure~\ref{fig:ProgEnYe}) that correspond to the sharp changes in composition, representing the structures left by different burning stages of the star. 
For the \Template\ and \SiI\ models, moving from the C shell toward the center, one encounters four sharp drops in entropy (Figure~\ref{fig:ProgEnYe}(a)) of approximately 0.7~\kbbar\ or more. The innermost jump is at around 1.1 \msun\ for all of the models, representing the boundary between the inner iron core, which was formed by the Si-core burning, and the outer iron core, formed by Si-shell burning (Figure 10 in \citetalias{DaJoHe19}). The other three jumps are at the mass coordinates $M\rm_{Fe}^{psn}$, $M\rm_{Si}^{psn}$ and $M\rm_{ONe}^{psn}$ reported in Figure~\ref{fig:Progenitor} and Table \ref{tab:progenitor}.
Between these drops, the entropy is nearly flat, forming steps.
The boundary $M\rm_{Fe}^{psn}$ also corresponds to a sharp drop in \Ye\ (see Figure~\ref{fig:ProgEnYe}(b)).
The elemental abundances also show sharp differences in the subscripted species at these boundaries, as Figure \ref{fig:ProgStruc} shows.

For the \SiII\ case, the second outermost of those steps in entropy, corresponding to $M\rm_{Si}^{psn}$, is much smaller ($< 0.5$~\kbbar) and also narrower in mass. 
In the composition, this second step is the region with a significant oxygen abundance free from neon. 
For the \SiIII\ case, this middle entropy step is completely missing.  
Visually, the outermost step in Figure~\ref{fig:ProgEnYe}(a) has extended far enough inward to encompass the second step. 
The composition at the onset of collapse, $t=0$~s, (Figure~\ref{fig:ProgStruc}) shows that there is no shell that is rich in oxygen but free of neon.  
Instead, the Si shell transitions directly to the ONe shell in \SiIII. 

Physically, for those models with strong convective boundary mixing, like \SiII\ and \SiIII, the small tail of the previous burning element does not result in a significant change in the physical properties like temperature, \Ye\ and entropy. 
For \SiIII, which is the model with the largest convective boundary mixing effect, this leads to no significant change in physical parameters like \Ye\ or entropy that would indicate an individual ONe shell, so we label the edge of these two shells as the same edge at 1.82 \msun\ instead of using the 1.68 \msun\ and 1.82 \msun\ for $M\rm_{Si}^{psn}$ and $M\rm_{ONe}^{psn}$ in \citetalias{DaJoHe19}. For \SiI, there is a small entropy change at the original Si/ONe boundary at 1.80 \msun\ defined in \citetalias{DaJoHe19} due to the oxygen tail. In this paper, we label the larger jump in entropy and \Ye\ at 1.93 \msun\ in \SiI\ as the boundary between the Si and ONe shells, consistent with other models (Table \ref{tab:progenitor}).

\section{Simulation Setup} \label{sec:setup}

The pre-supernova progenitor profiles described above serve as the initial condition of our CCSN simulations.
All supernova simulations in this work were computed using the \chimera\ neutrino radiation hydrodynamics code \citep{BrBlHi20} and are part of the \chimera\ G series of simulations.
\chimera\ uses the piecewise parabolic method with Lagrangian remap (PPMLR) for hydrodynamics, multipole self gravitation with a monopole general relativistic potential correction, ray-by-ray 4-species neutrino transport by the flux-limited diffusion method.
The neutrino opacities used are include those from \chimera\ F-series simulations \citep{BrSiLe23} with the addition of neutrino pair conversion \citep[$\nue\nuebar \rightarrow \numt\numtbar$,][]{BuJaKe03} for densities greater than $10^{12}$~\gcc.

\chimera\ utilizes a dense nuclear equation of state at high temperatures where nuclear statistical equilibrium (NSE) applies and a nuclear network for lower temperatures. 
The NSE equation of state (EoS) is the SFHo EoS of \citet{StHeFi13} incorporated into \chimera\ \citep{Land18}  using the WeakLib\footnote{\url{https://github.com/starkiller-astro/weaklib}} framework via the CompOSE\footnote{\url{https://compose.obspm.fr}} database.
New for Series-G runs, we use the \cite{TiSw00} `Helmholtz' electron EoS throughout.
In regions out of NSE, we use XNet \citep{HiTh99b} with the {\tt CCSN52} network designed to capture most isotopes and dominant energy-generating reaction flows relevant to NSE freezeout under CCSN conditions and reasonably approximate Fe-peak nucleosynthesis. 
The isotopes included are \isotope{n}{}, \isotope{H}{1}, \isotope{He}{4},   \isotope{C}{12}, \isotope{N}{14}, \isotope{O}{16}, \isotope{F}{19}, \isotope{Ne}{20}, \isotope{Na}{23}, \isotope{Mg}{24}, \isotope{Al}{27}, \isotope{Si}{28}, \isotope{P}{31}, \isotope{S}{32}, \isotope{Cl}{35}, \isotope{Ar}{36}, \isotope{K}{39}, \isotope{Ca}{40}, \isotope{Sc}{43}, \isotope{Ti}{44},  \isotope{V}{47}, \isotope{Cr}{48}, \isotope{Mn}{51}, \isotope{Fe}{52\textrm{--}60}, \isotope{Co}{54\textrm{--}62}, \isotope{Ni}{56\textrm{--}64}, \isotope{Cu}{59}, and \isotope{Zn}{60}.
Reaction rates are taken from the REACLIB\footnote{\url{https://groups.nscl.msu.edu/jina/reaclib/db/}} compilation (V2.0) \citep{CyAmFe10} and supplemented/supplanted with $\beta$-decay rates and electron capture rates on heavy nuclei \citep{FuFoNe85,OdHiMu94,LaMa00}.

To resolve fluid flows as close to the center as possible without excessive time step restrictions, we utilize a cell merging scheme (E.~J. Lentz et al., in prep.) in the lateral, $\theta$, hydrodynamic sweep.
Cells are merged during the lateral sweep to keep the radial and lateral cell dimensions approximately equal, utilizing the closest integer divisor of merged cells that meets that goal.
A single, 1-km radius zone remains spherical at the center, surrounded by radial shells inside the PNS approximately 100--200~m thick.

Each CCSN simulation is performed in 2D on a grid with 960 radial zones and 240 lateral zones, and assumes axial symmetry by applying the reflecting boundary condition for the boundary at the poles. 
Given that these simulations are part of \chimera\ G series of simulations, the 25 \msun\ ZAMS mass, and the authorship of the paper of the progenitor \citep{DaJoHe19}, the simulations are prefixed G25-DJH19. 
In later discussions and figures, the \Template\ model is directly referred to as the simulation name, while the other three models are named with a suffix that matches the progenitor name in \citetalias{DaJoHe19}. 
We also use the progenitor name as the abbreviation for our simulation models in our paper.

\section{Simulation Results and Analysis} \label{sec:Results}

\begin{figure}

    \fig{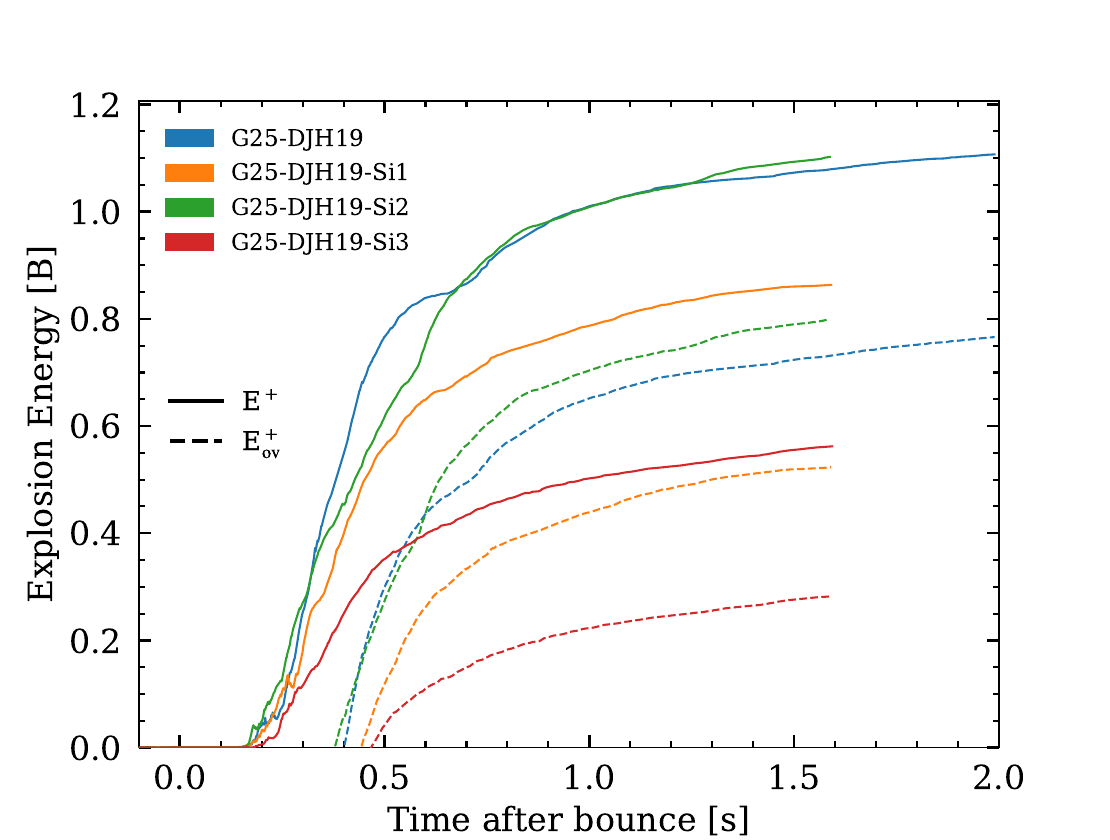}{\columnwidth}{(a)}
    \fig{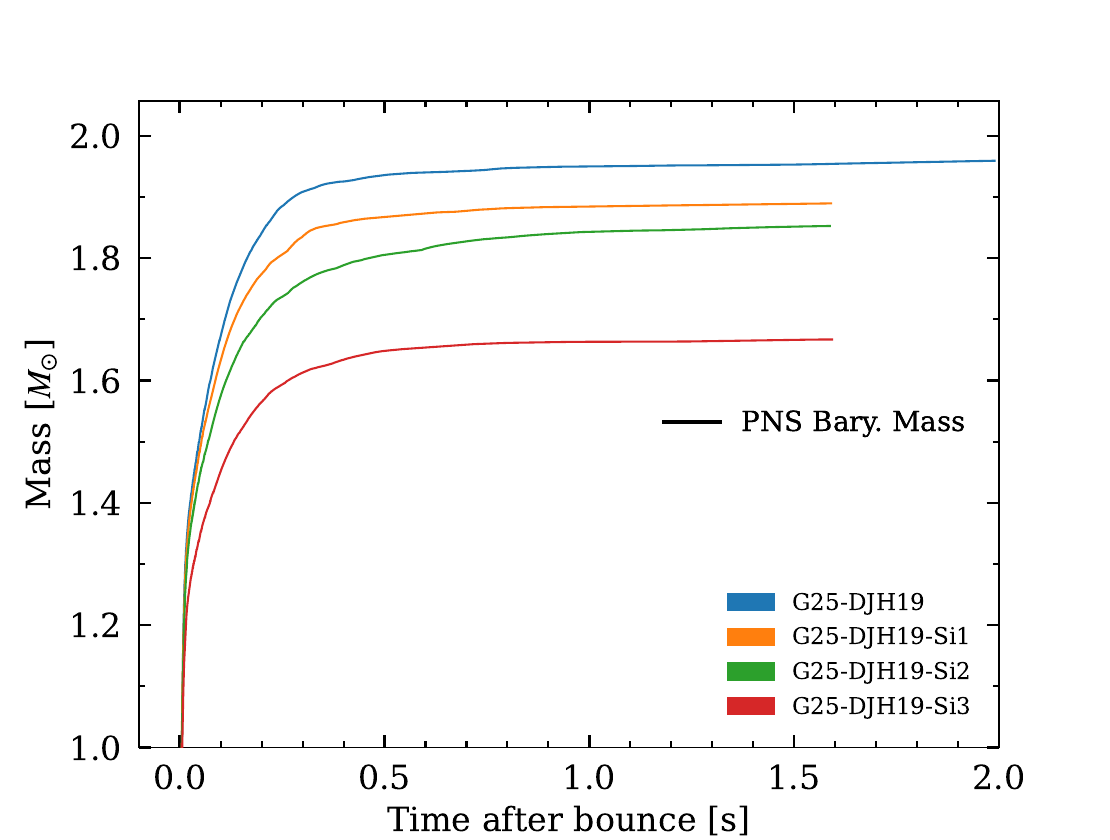}{\columnwidth}{(b)}
    \fig{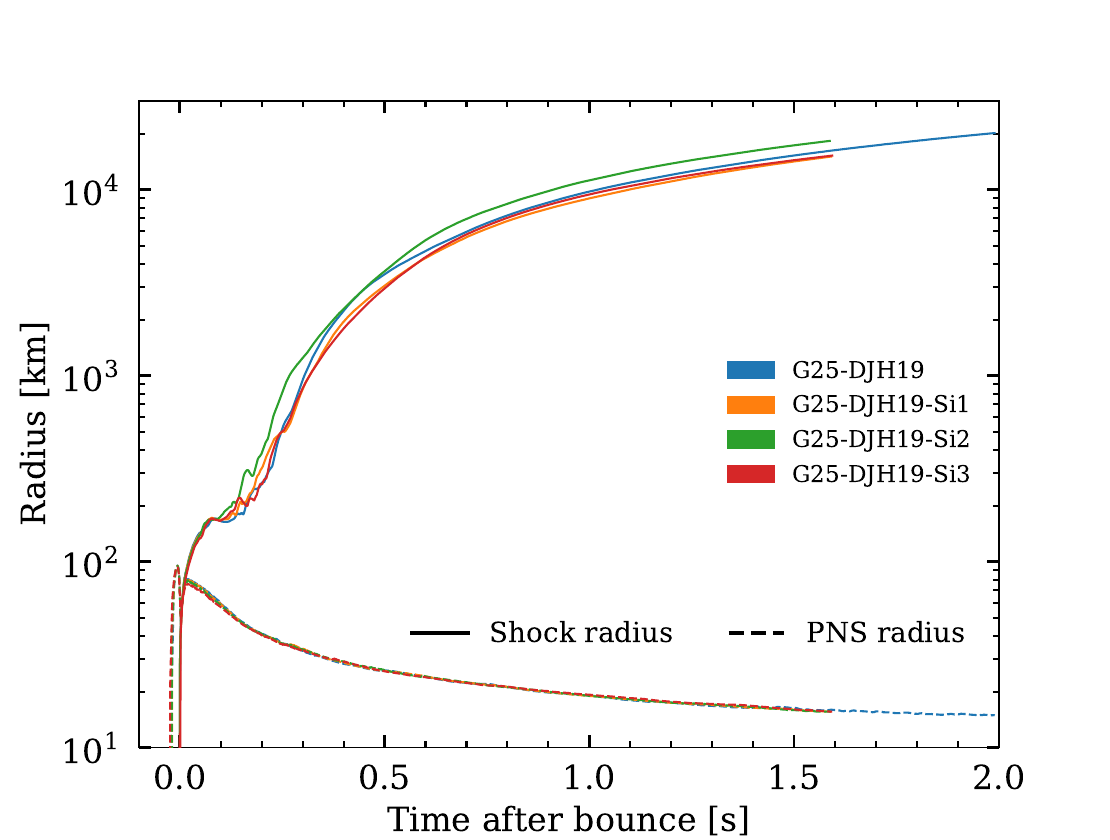}{\columnwidth}{(c)}

 	\caption{(a): Diagnostic energy (solid line) and estimated explosion energy (dashed line) as functions of time for the 4 simulations, where $1\rm B = 10^{51} \ ergs$ \citep{Weinberg_2006}. (b): PNS masses as functions of time for the 4 simulations. (c): Shock (solid line) and PNS (dashed line) radii as functions of time for the 4 simulations.}
 	\label{fig:EnergyMass}
\end{figure}

All four 25 \msun\ models have successfully exploded in our 2D simulations, but their properties differ, even in the most basic physical quantities like explosion energy, mass, and shock radius (Figure \ref{fig:EnergyMass}). Since there is considerable variation in the time each simulation takes to reach bounce ($t_\text{bounce}$), in most discussions below, we report the post-bounce time $\tpb = t - t_\text{bounce}$ instead of the time from initial time zero ($t = 0$) set when we start our simulations from the provided progenitors.

Diagnostic energy \Ediag\ is the sum of the total energy for all zones between the shock and PNS with positive total energy, $E_{\rm thermal}+E_{\rm kinetic} + E_{\rm grav} > 0$, where the three terms represent the internal, kinetic, and gravitational binding energies \citep{JaHaHu12,BrLeHi16}. The estimated explosion energy plotted in Figure~\ref{fig:EnergyMass}(a), \Ediagov, is a traditional way to estimate the eventual explosion energy of the supernova by correcting \Ediag\ for the binding energy of the envelope outside the shock \citep{BrLeHi16}. The successful explosions in these 2D simulations are demonstrated by the persistently positive explosion energy \Ediagov\ after 400--500~ms plotted in Figure \ref{fig:EnergyMass}(a). 
Simulations were stopped when the \Template\ model had run through the initial 2~s post-bounce and all of the other models were at 1.6~s post-bounce, with the flattening of the \Ediag\ energy curves signaling the end of the neutrino heating.

The unbound mass is the mass of the material that satisfies $\Ediag\ > 0$. The PNS baryonic mass is plotted in Figure \ref{fig:EnergyMass}(b) with the mass enclosed by the shock. The PNS is defined as all matter with $\rho \geq 10^{11} \ \mathrm{g/cm^3}$.
The evolution of the shock radius and the outer radius of the PNS are shown in Figure~\ref{fig:EnergyMass}(c).

\begin{deluxetable}{lllll}[t]
\tablecaption{Simulation Outcomes} \label{tab:simulation}

\tablehead{\colhead{Property} & \colhead{\Template} & \colhead{\SiI} & \colhead{\SiII} & \colhead{\SiIII}   } 

\startdata
		$M_{\rm PNS} \ (\msun)$ & 1.95 (1.96) & 1.88 & 1.85 & 1.66\\  
        $t_{\rm bounce} \ (\rm s)$ & 0.240 & 0.218 & 0.198 & 0.155 \\
        $t_{\rm pb, revive} \ (\rm s)$ & 0.121 & 0.117 & 0.093 & 0.100 \\
        $t_{\rm pb, Fe/Si} \ (\rm s)$ & 0.074 & 0.063 & 0.055 & 0.060\\
        $\Delta t \ (\rm s)$ &  0.047  & 0.054 & 0.038 & 0.040 \\
        $t_{\rm pb, Si/O} \ (\rm s)$ & 0.290 & 0.320 & 0.317 & 0.523\\
        $t_{\rm pb, O/C} \ (\rm s)$ & 0.660 & 0.590 & 0.421 & 0.523\\
        $\Ediag \ (\rm B)$  & 1.079 (1.106) & 0.863 & 1.102 & 0.563 \\ 
        $\Ediagov \ (\rm B)$  & 0.731 (0.766) & 0.523 & 0.798 & 0.282 \\ 
\enddata
\tablecomments{See text for definitions. All final properties evaluated at 1.6~s post-bounce; 2.0~s value for \Template\ shown in parentheses.}
\end{deluxetable}

\subsection{Iron Core and PNS Mass} \label{subsec:PNS}

According to the progenitor profile, as we can see in Figure \ref{fig:Progenitor}, the \Template--\SiI--\SiII--\SiIII\ sequence shows a decreasing trend in the progenitors' Fe core masses, with the \Template\ progenitor having 15.9\%  more massive iron core than the least massive \SiIII. 
We can explain these differences by considering the impact of \Ye\ on the Chandrasekhar limit \citep{Yahi83}:
\begin{equation}
	M_{\rm Ch}= 1.44 \left( \frac{\Ye}{0.5} \right) ^{2} \msun.
    \label{eq:Mch}
\end{equation}
The \Ye\ of the inner Fe core exhibits a decreasing trend following the \Template--\SiI--\SiII--\SiIII\ sequence. According to Equation \ref{eq:Mch}, the mass of the Fe core at collapse should follow the same trend. By looking at Figure 10 in \citetalias{DaJoHe19}, we infer that these differences are caused by slower growth of the Fe core with more CBM and hence the different Si shell burning time before collapse after changing the $f_{\rm CBM}$ at the end of the core oxygen burning. The models with the progressively longer burning times have lower \Ye\ and hence smaller iron cores at the onset of collapse.

Figure \ref{fig:EnergyMass}(b) shows a clear ordering \Template--\SiI--\SiII--\SiIII\ in decreasing PNS masses matching the Fe core mass trend. The PNS baryon masses were stable at the end of our simulation, indicating very little accretion is occurring. The \Template\ model has the most massive PNS (1.95 \msun), while the \SiIII\ model led to the least massive (1.66 \msun)  PNS at 1.6 s post-bounce. The mass difference between the most massive PNS and the least massive PNS is $\approx$17.5\%, very similar to the fractional difference in the Fe core mass. If we assume a similar density distribution inside the PNS, the gravitational potential energy released during the formation of the PNS can be approximated by
\begin{equation}
E_{\rm grav} \sim \frac{GM_{\rm PNS}^2}{R_{\rm PNS}},
\end{equation}
the change of which is the energy available to power the neutrino heating mechanism and the explosion. 
As these PNSs have a similar radius (Figure \ref{fig:Radius}), there is roughly a 38.0\% difference in the gravitational potential released during the collapse.

The iron core represents the initial collapsing region, although later accretion and the explosion dynamics will cause $M_{\rm PNS} > M_{\rm Fe}$. Therefore, variation in the mass of the iron core can be expected to affect the PNS mass evolution significantly. Our simulation supports this trend for equal ZAMS mass stars.

\subsection{Shock Revival and the Fe/Si Boundary} \label{subsec:Fe/Si}

\begin{figure}
 	\fig{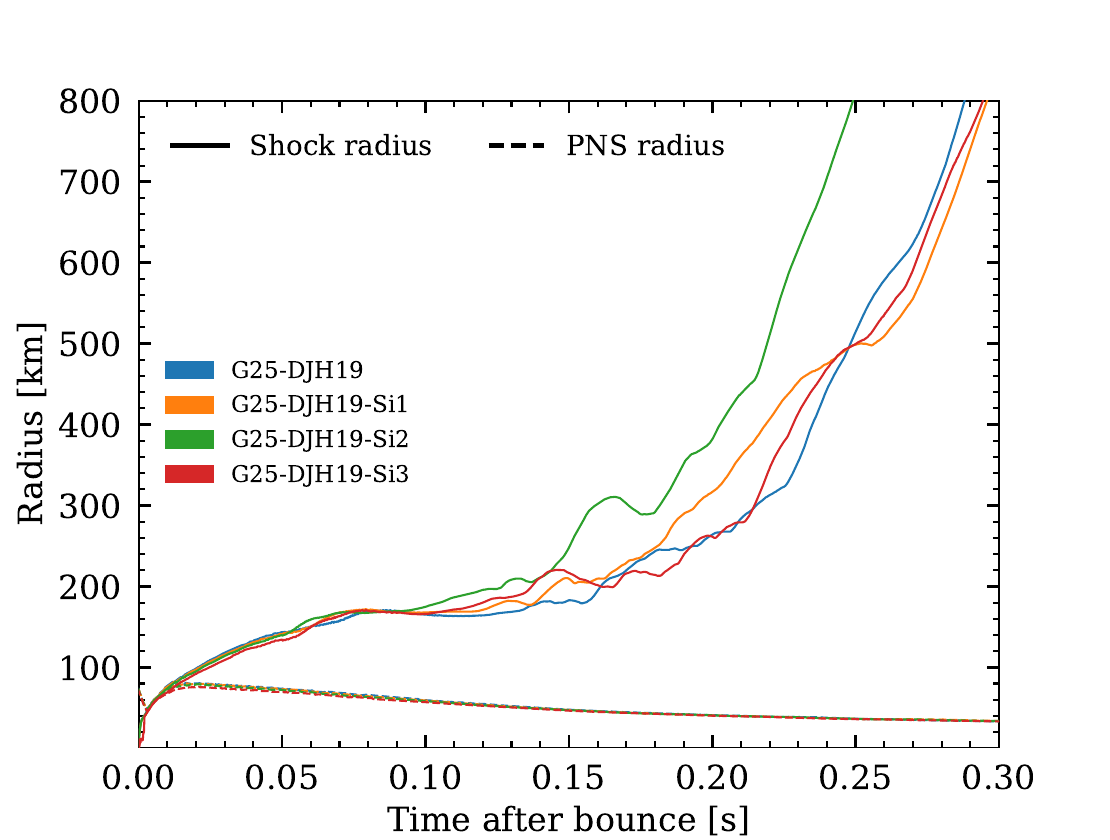}{\columnwidth}{} 

 	\caption{Radius as a function of time showing the early details until 300 ms post-bounce.}
 	\label{fig:Radius}
\end{figure}

For core-collapse supernovae, the shock forms after the initial pressure wave of the bounce in the inner core becomes supersonic as it passes the sonic point into the outer Fe core. As the shock propagates in the star, the shock is weakened by photodisintegration and neutrino emission behind the shock \citep{Br89a,Br89,MyBl89,BaCo90}.
For all four of our 25 \msun\ models, the shock stalls, i.e., the shock velocity $v_{\rm shock } \sim 0$, around 70--80~ms after bounce, showing as a plateau or a slight decrease in shock radius (Figure \ref{fig:Radius}).

\begin{figure}
 	\fig{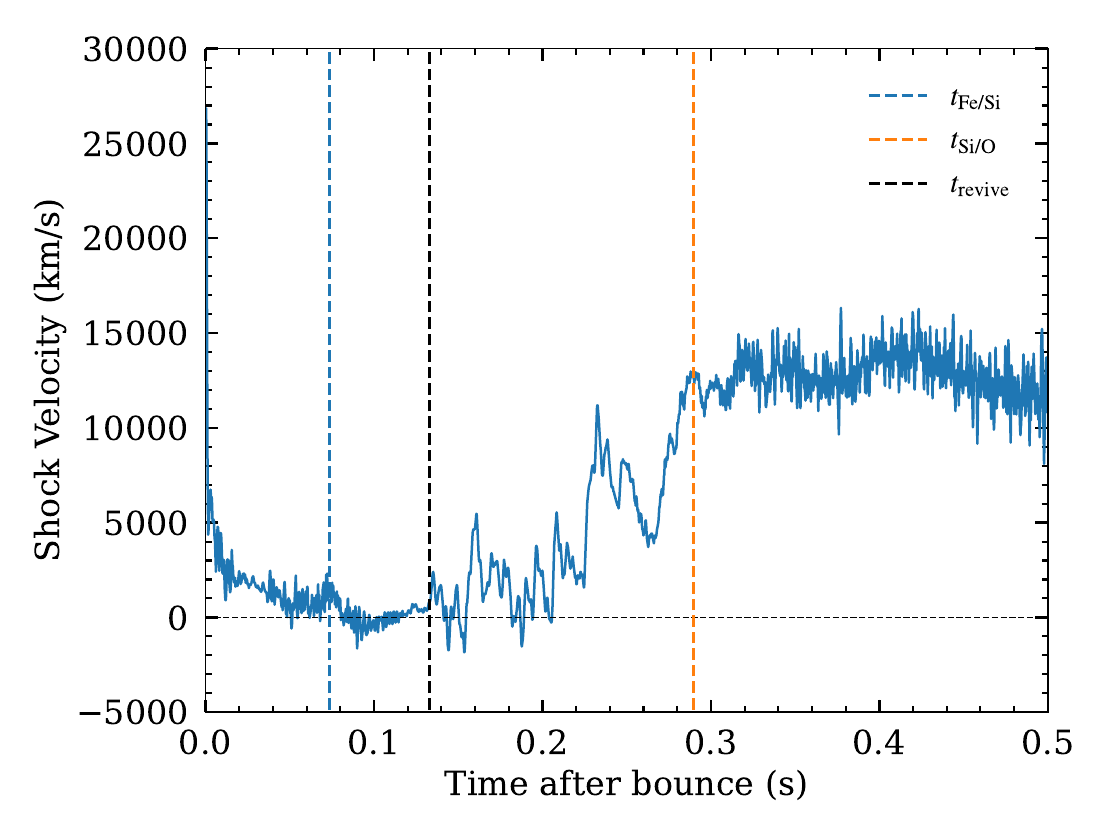}{\columnwidth}{}

 	\caption{Shock velocity as a function of time for the \Template\ model in this paper. The data is smoothed by applying a Savitzky-Golay filter.}
 	\label{fig:Velocity}
\end{figure}

However, the shock is revived at different times for the four models. In this paper, we define shock revival as the time of the first significant increase in the radius of the shock after the stalled phase, as identified by examining both the shock radius (Figure \ref{fig:Radius}) and the shock velocity (Figure \ref{fig:Velocity}). From the earliest to the latest, this follows the sequence \SiII\ (0.093 s) -- \SiIII\ (0.100 s) -- \SiI\ (0.117 s) -- \Template\ (0.132 s). The timing of the shock reaching 400 km \citep{NoBuAl10,HaMaMu12,Couc13b,ChLeHi26} or 500 km \citep{BrMeHi13,PeHeFr15} is another common determination of shock revival. Our ordering of the shock revival times is broadly consistent with the time ordering for the shock to reach 400 km, in that \SiII\ is the first and the \Template\ is the last. But this sequence is distinctly different from the sequence found for the PNS and the progenitor iron core mass. This suggests a different progenitor feature is responsible for the times of shock revival.

\begin{figure}

    \fig{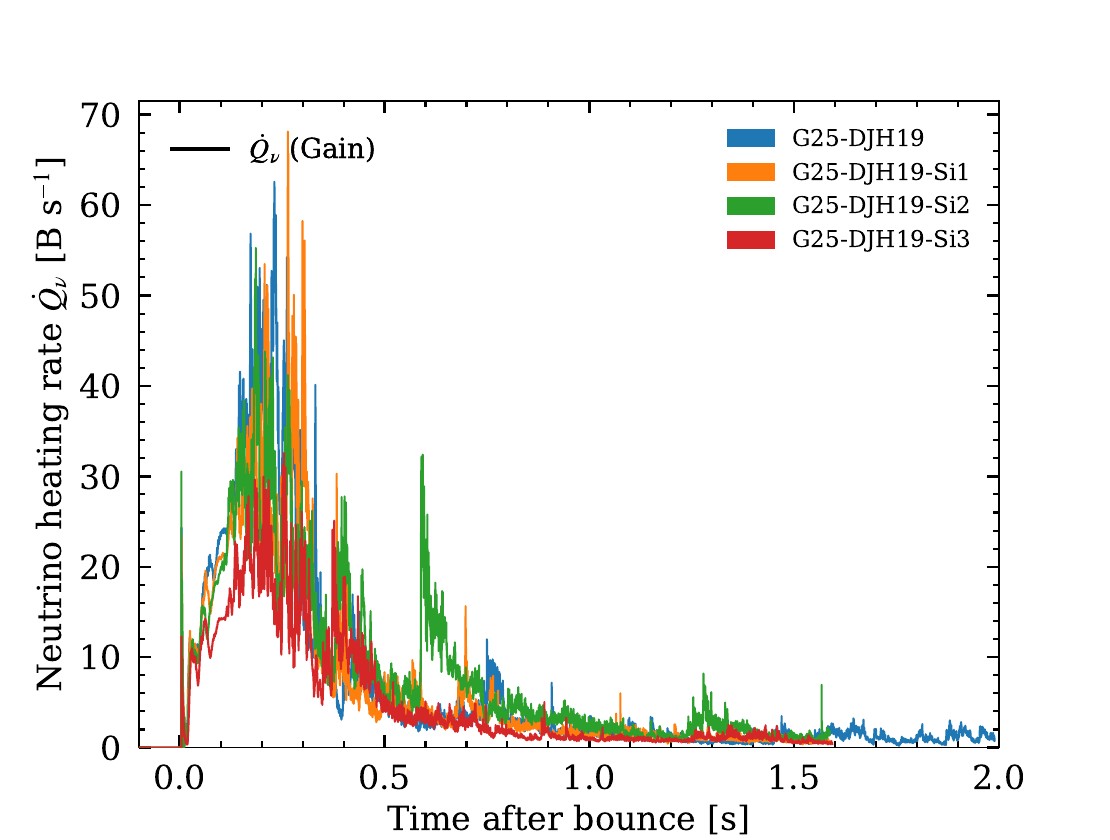}{\columnwidth}{(a)}
    \fig{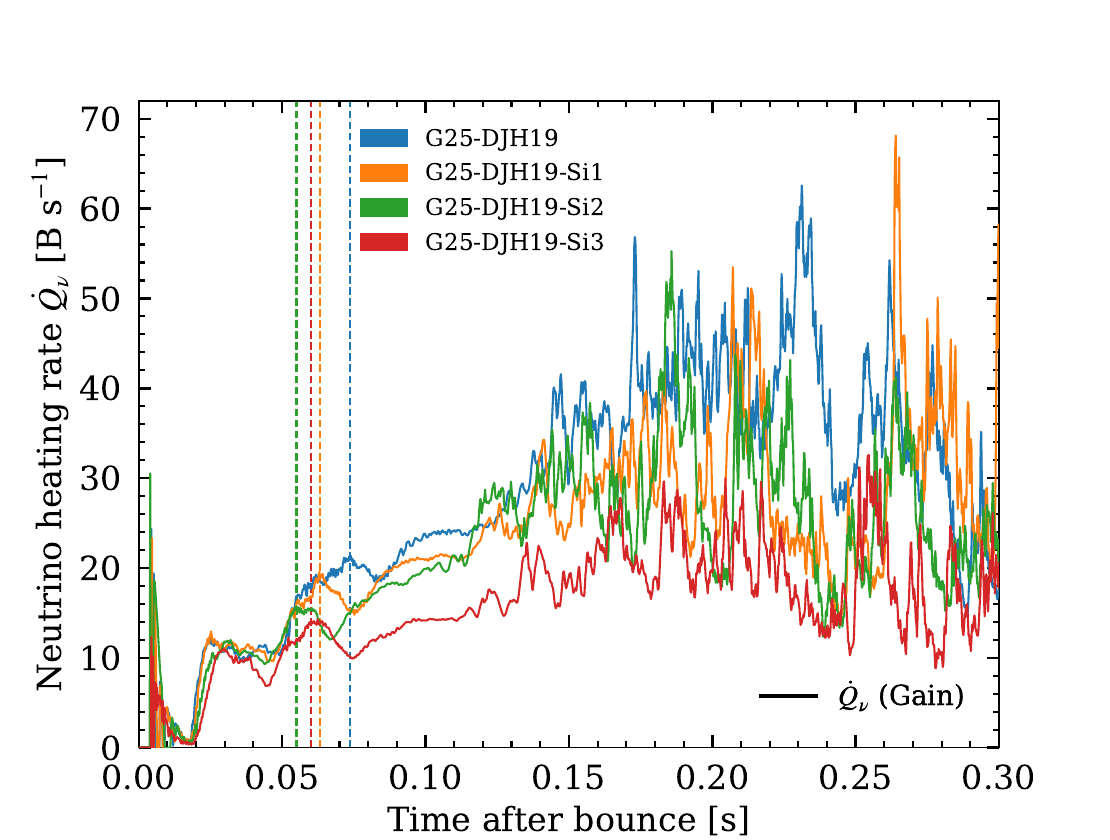}{\columnwidth}{(b)}

 	\caption{(a): The neutrino heating-time plot shows the full duration of the simulations. (b): The neutrino heating-time plot shows the early details up to 300 ms post-bounce. The vertical dashed lines represent the time when the shock front crossed the Fe/Si boundary (see Table \ref{tab:simulation}).}
 	\label{fig:Heating}
\end{figure}

At the stalled shock, neutrino heating is competing with ram pressure from infalling material and the energy loss processes of the shock \citep{Ja01,BoRo24}, like photodisintegration and the neutrino cooling behind the shock. It is natural to expect some features to exist in neutrino heating curves that are related to shock revival during the deceleration and stalling phase. During the shock-deceleration phase, the heating rates indeed show peaks between 50--80 ms for all models (Figure \ref{fig:Heating}). The time sequence for these peaks is \SiII--\SiIII--\SiI--\Template, matching the trend we found for the shock revival. 

\begin{figure}

    \fig{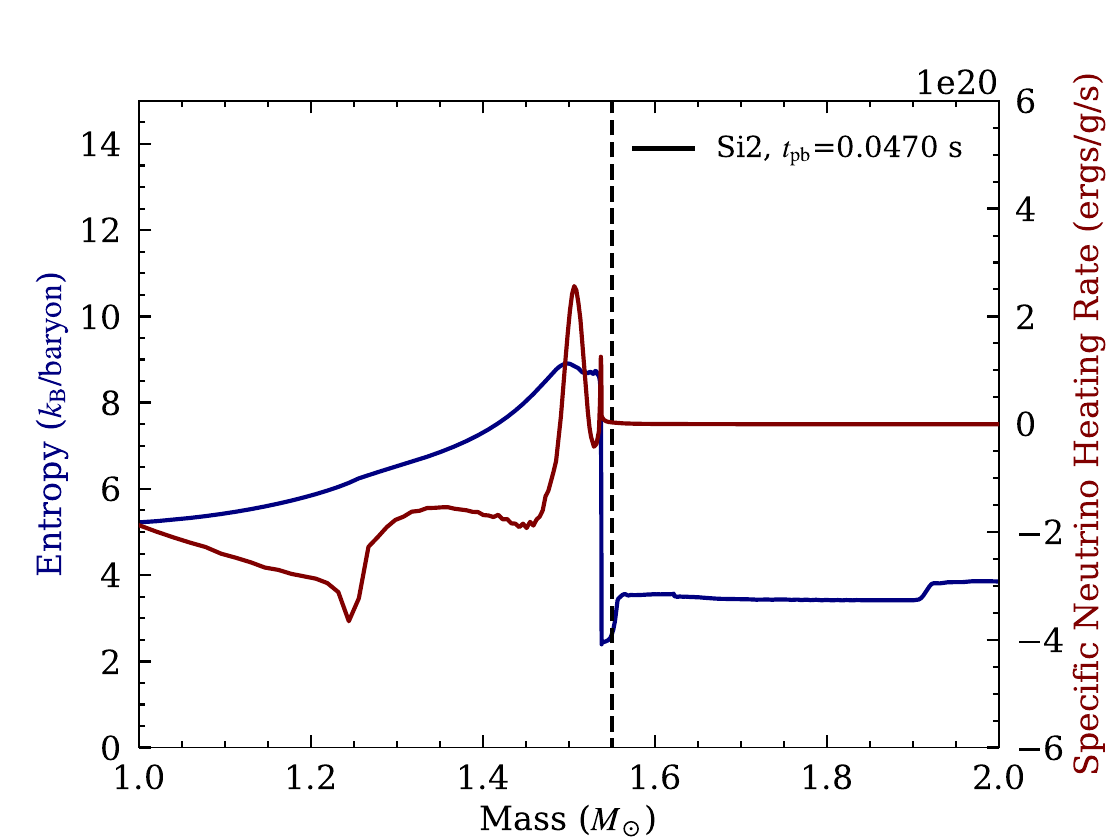}{\columnwidth}{(a)} \\
    \fig{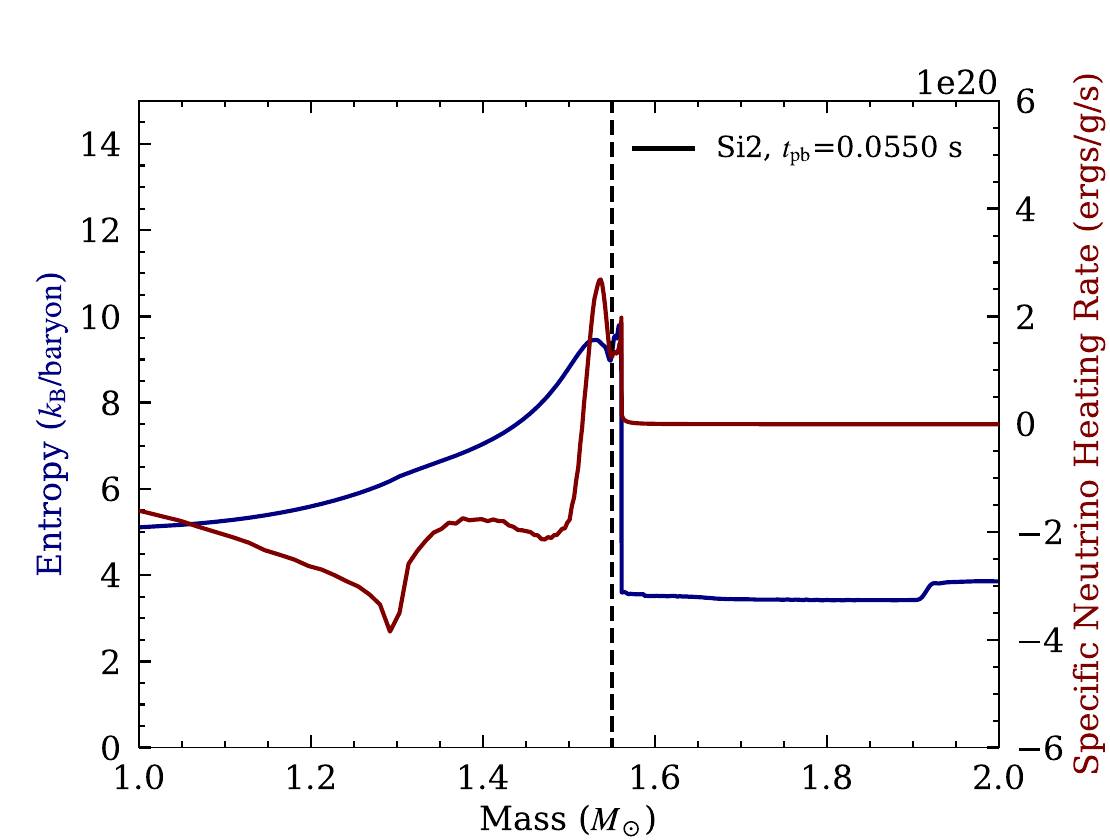}{\columnwidth}{(b)} \\
    \fig{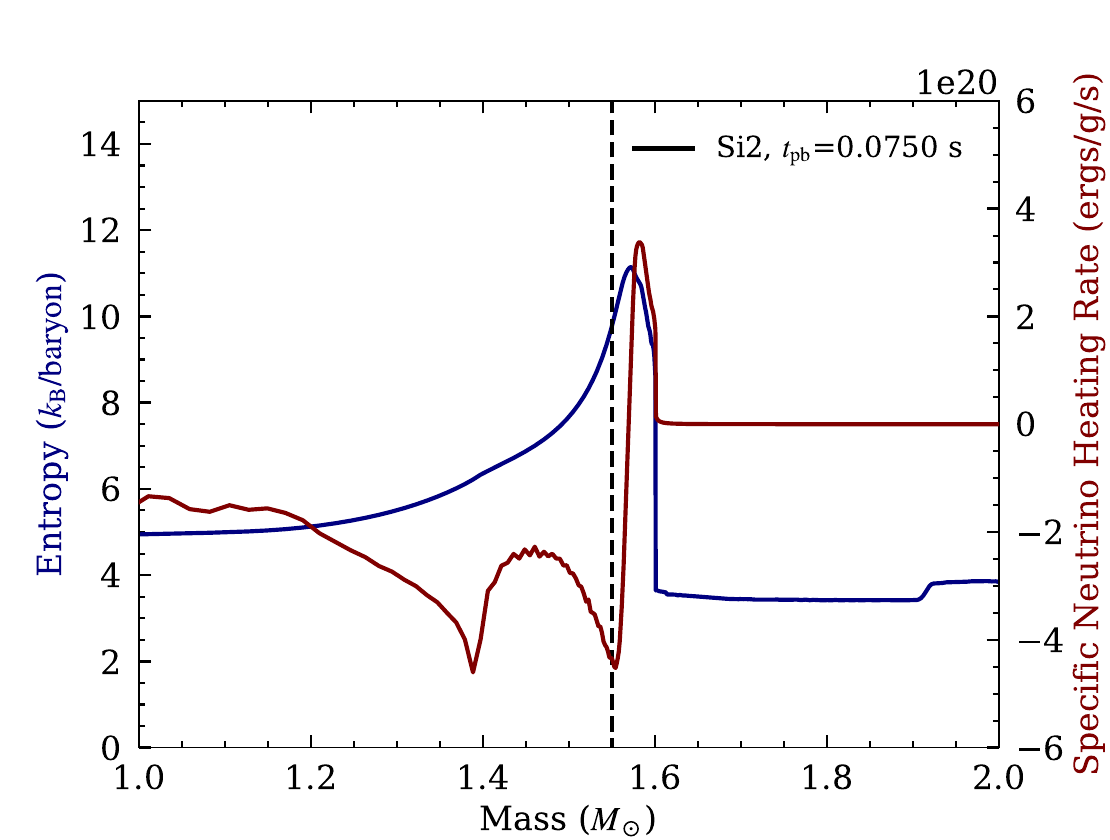}{\columnwidth}{(c)} \\
 	\caption{Angle averaged entropy and the specific neutrino heating rate versus mass for the \SiII\ simulation at (a) 8~ms before, (b) at, and (c) 20~ms after crossing the Fe/Si boundary. Dashed vertical line is the edge of the progenitor iron core.}
 	\label{fig:EntropyDenu}

\end{figure}

\begin{figure}[htbp]

    \fig{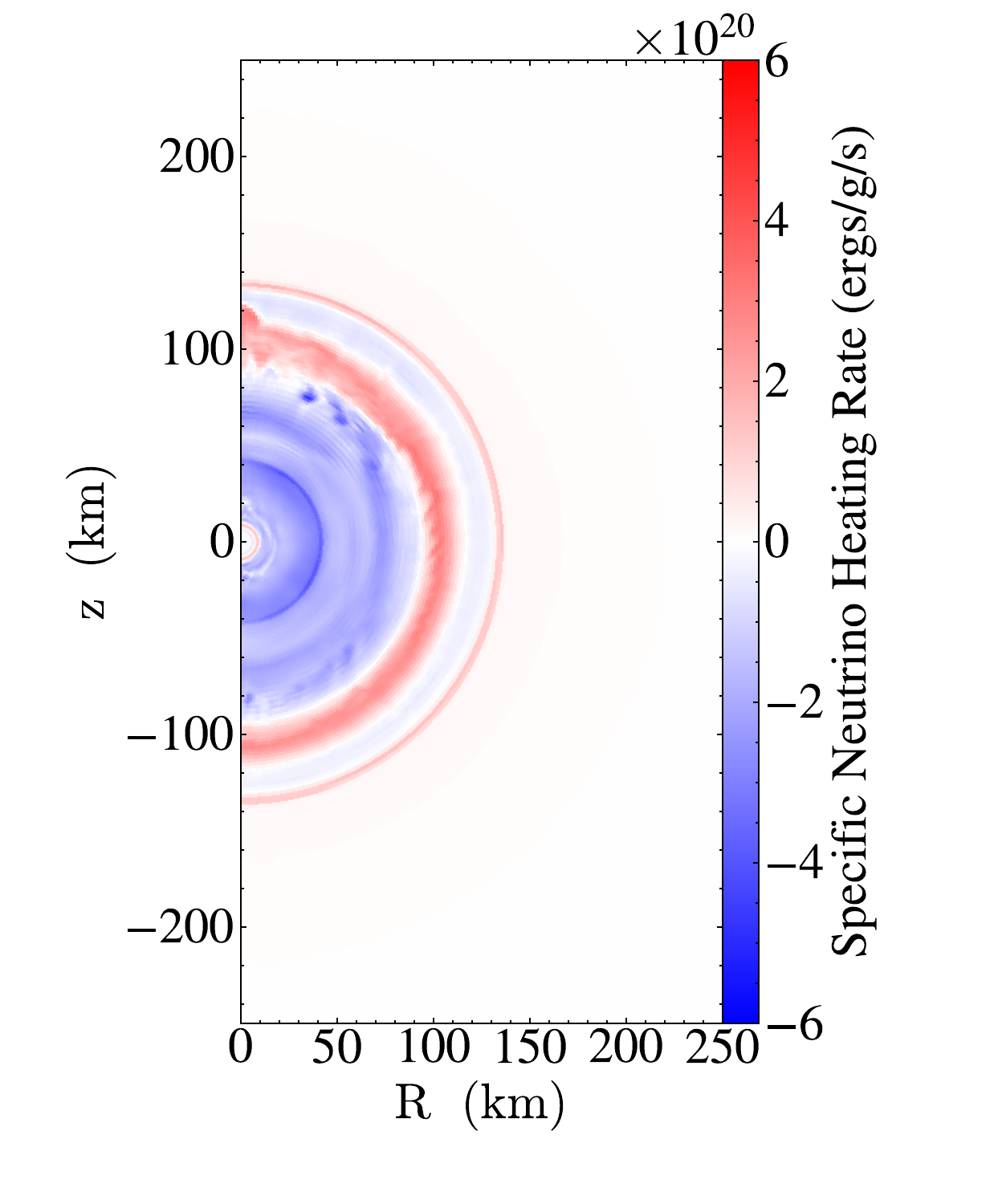}{0.49\columnwidth}{(a)} 
    \fig{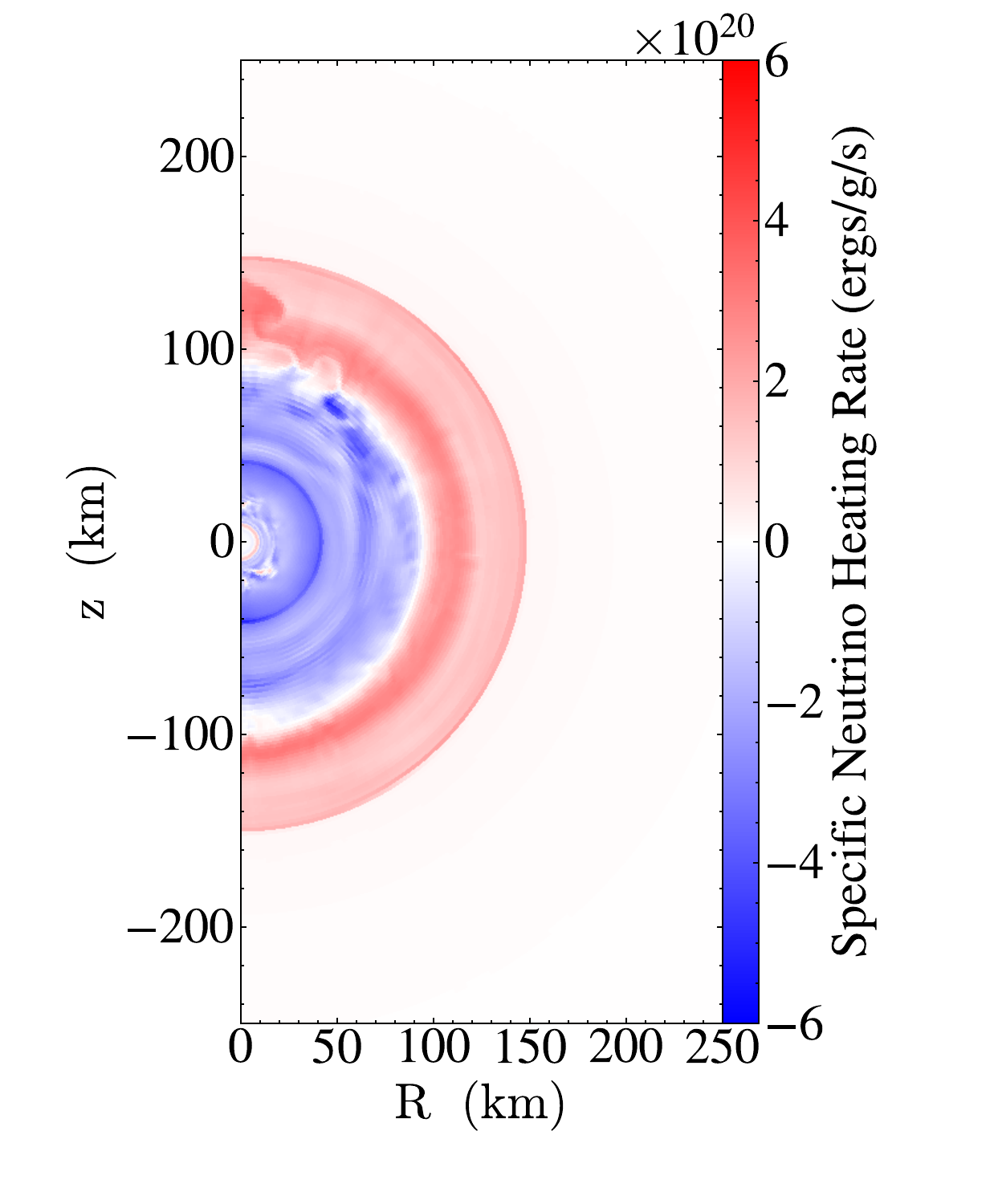}{0.49\columnwidth}{(b)} 
    \fig{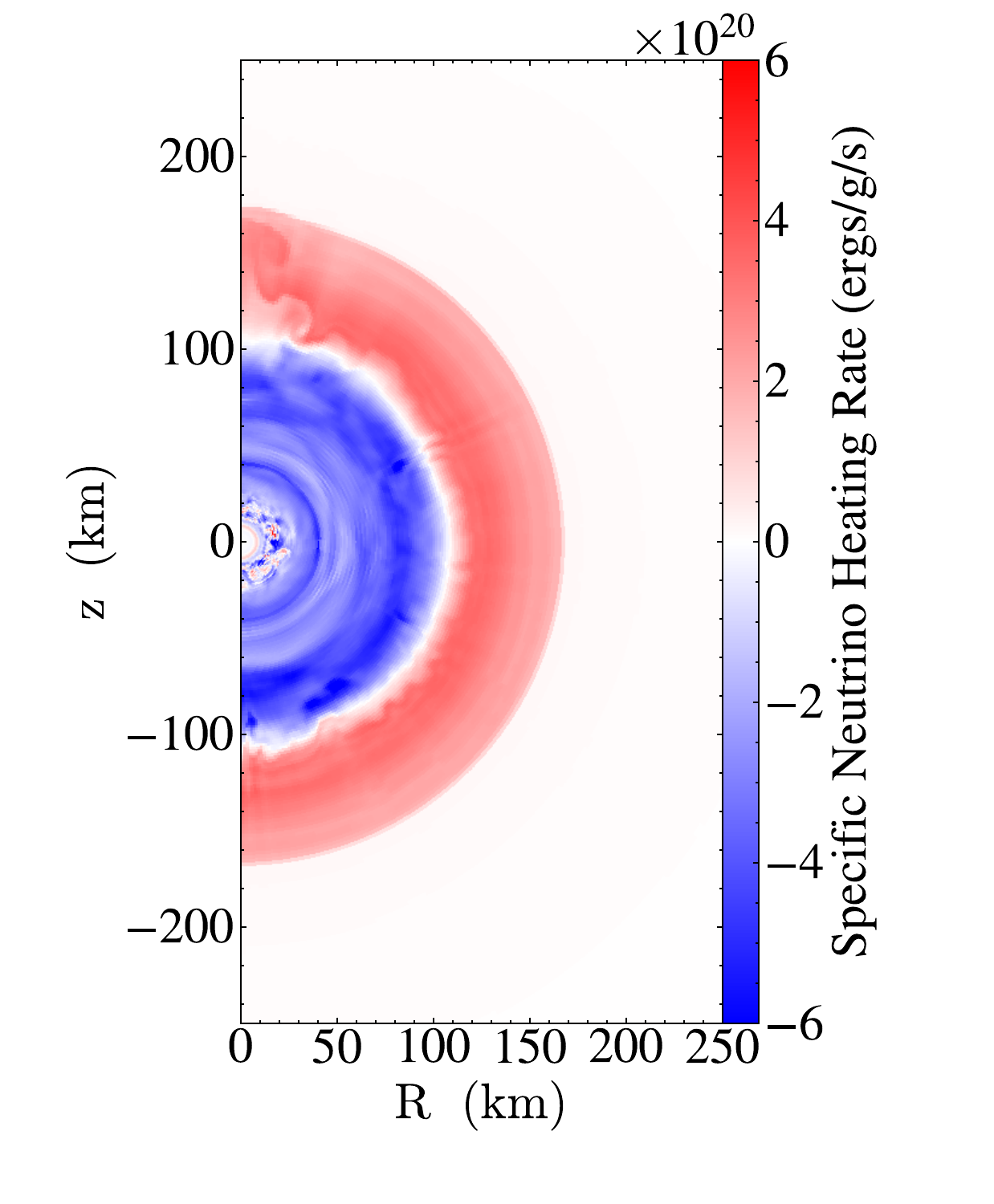}{0.49\columnwidth}{(c)}
    \fig{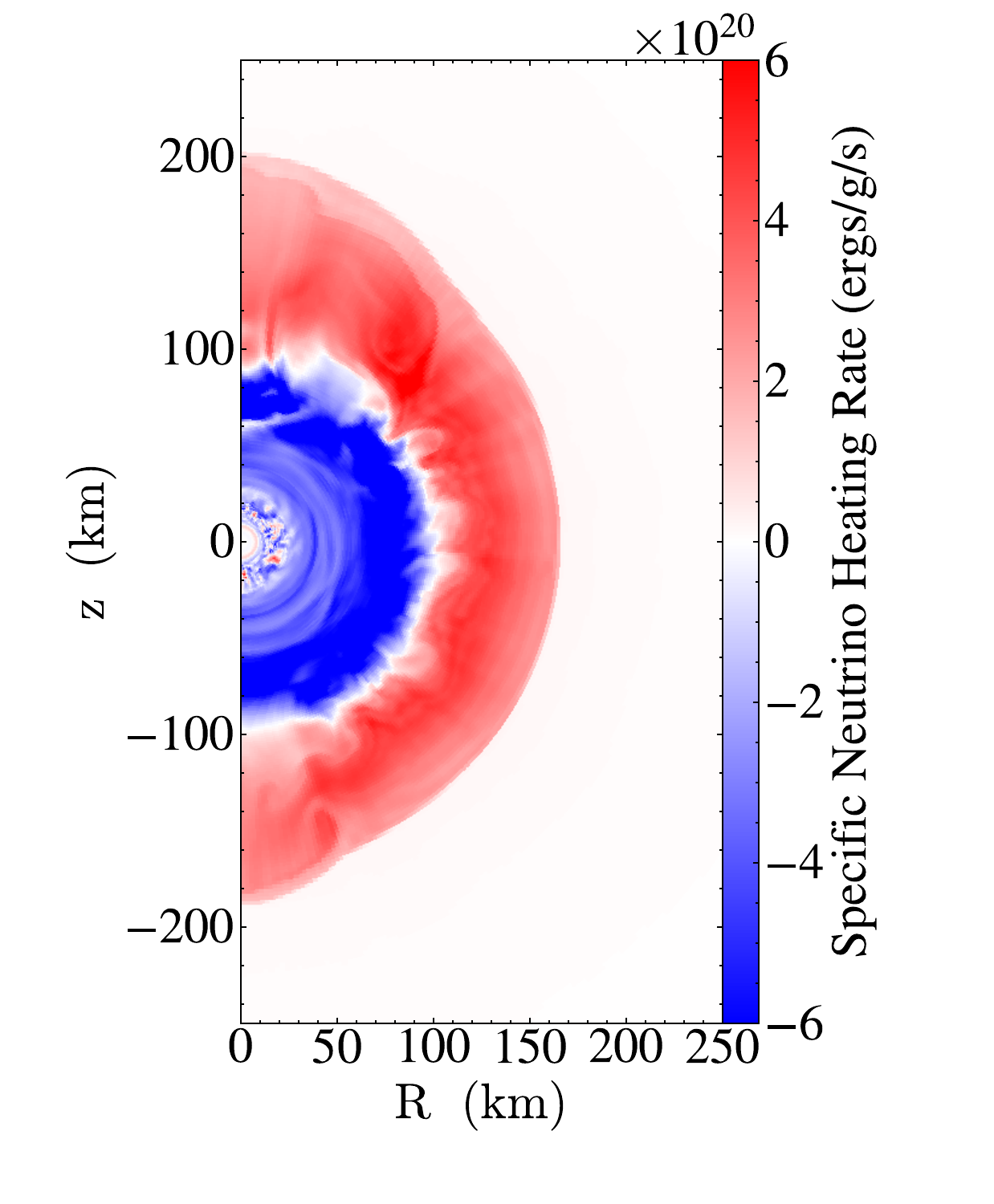}{0.49\columnwidth}{(d)}

 	\caption{2D psuedocolor plot showing specific neutrino heating rate for the inner 250 km of the \SiII\ model at (a) 0.0470 s post-bounce, (b) 0.0550 s post-bounce, (c) 0.0750 s post-bounce, and (d) 0.0930 s post-bounce when the shock revived.}
 	\label{fig:Si2denuSlices}
\end{figure}

Comparing the timing of these peaks with the progress of the progenitor structure toward the shock reveals that these local peaks in heating are coincident with the shocks crossing the boundary between the iron core and the silicon shell in each of the four models. 

We examine the radial structure of the neutrino heating rate and entropy from the Fe/Si boundary to the shock to shock revival. All four models show consistent pattern changes, as illustrated in Figures \ref{fig:EntropyDenu} and \ref{fig:Si2denuSlices} for the \SiII\ simulation:
\begin{enumerate}

\item When the shock is still in the iron core, the heating region is well behind the shock, separated from it by a cooling region (except for heating directly within the shock).  The heating region is mildly convectively unstable ($dS/dr < ~ 0$), but is separated from the shock by a convectively stable layer (Figures \ref{fig:EntropyDenu}(a) and \ref{fig:Si2denuSlices}(a)).

\item As the shock exits the Fe core, the cooling region just behind the shock becomes a progressively stronger heating region (Figures \ref{fig:EntropyDenu}(b) and \ref{fig:Si2denuSlices}(b)).

\item With the heating region now reaching the shock, the region of convective instability also grows until it too reaches the back of the shock. $dS/dr$ becomes more negative, indicating greater convective instability (Figures \ref{fig:EntropyDenu}(c) and \ref{fig:Si2denuSlices}(c)). After a short period, convection encompasses the entire heating region (Figure \ref{fig:Si2denuSlices}(d)), transferring energy directly to the shock.   
\end{enumerate}

To explain this behavior, we examine the physical properties that change at the boundary between the iron core and the silicon shell, most importantly, the entropy and the elemental abundances. From Figure \ref{fig:EntropyDenu}, the entropy jump just above the Fe/Si boundary, the remnant of Si shell burning, alters the post-shock entropy after the shock crosses it, which leads to the sharp negative entropy gradient where $dS/dr < 0$. This entropy jump is associated with composition changes at the Fe/Si boundary, more free nucleons (neutrons and protons), $\alpha$ particles, and less-bound elements at the bottom of the Si shell. The abundance change leads to a decrease in the energy loss to photodisintegrate nuclei into nucleons. The neutrino heating rate from neutrino absobption on free nucleons is first boosted by the increase in the abundance of the free nucleons at the bottom of the Si shell. Eventually, as the matter continues to heat from contraction or neutrino interaction, the heated material will also contribute to the neutrino cooling.
More neutrinos released from the cooling will further enhance the heating rate above the new hot matter, thus altering the pattern in the neutrino heating rate and enhancing the negative entropy gradient to that shown in Figure \ref{fig:EntropyDenu}(c) for the shock material at the bottom of the silicon shell.

By comparing the shock revival time $t_{\rm revive}$, and the Fe/Si boundary crossing time $t_{\rm Fe/Si}$, we found that the time delay $\Delta t = t_{\rm revive} - t_{\rm Fe/Si}$ ranges from 38 to 54 ms for these models (Table \ref{tab:simulation}), providing the time needed for convection to develop sufficiently to push out the shock.

\begin{figure}[htbp]
    \fig{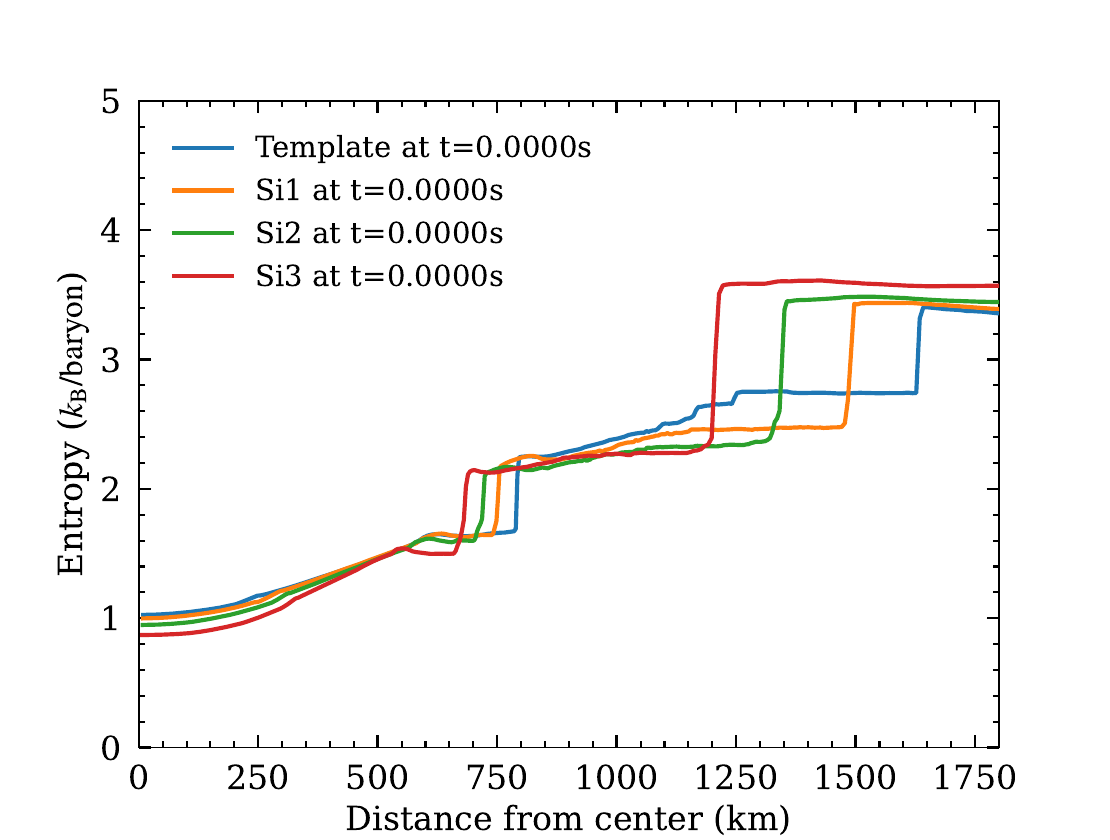}{\columnwidth}{(a)}
    \fig{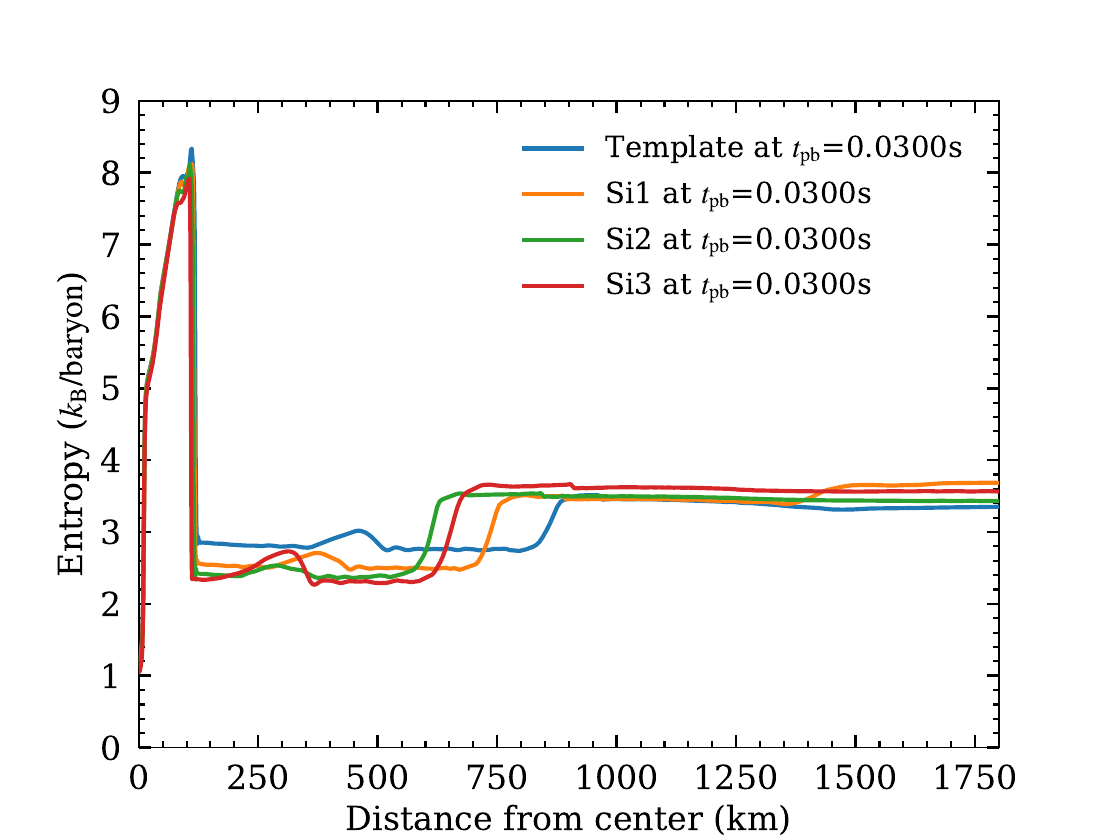}{\columnwidth}{(b)}

 	\caption{Panel(a): Entropy versus radius for the inner 1800 km at (a) $t=0$~s and (b) $\tpb= 0.0300$~s. At $t=0$~s left entropy jumps represent the edge between the iron core formed by silicon core burning and silicon shell burning \citep[See Figure 10 in][]{DaJoHe19};  right entropy jumps represent the position of the Fe/Si boundary.}
 	\label{fig:entroRShell}
\end{figure}

\begin{figure}[htbp]
 	\fig{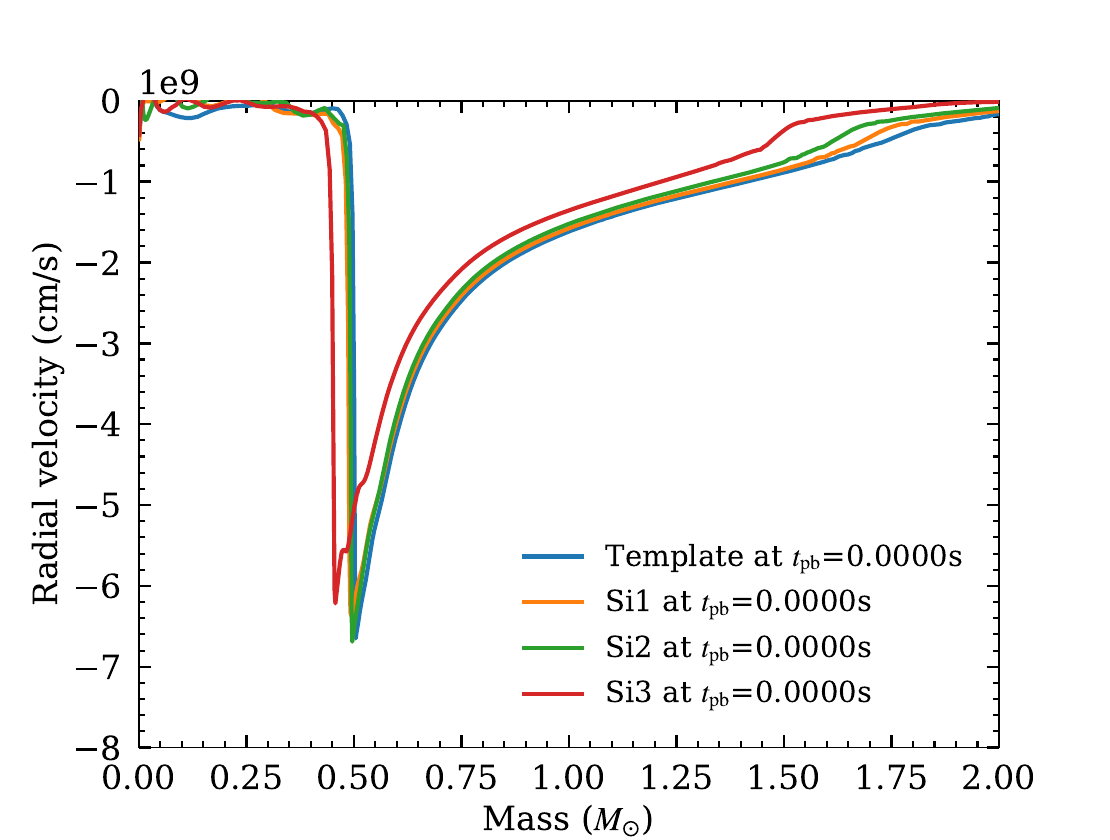}{\columnwidth}{}

 	\caption{Radial velocity versus mass at $\tpb=0$~s.}
 	\label{fig:uc}
\end{figure}

The timing sequence of the shock reaching the edge of the iron core, \SiII--\SiIII--\SiI--\Template, remains to be explained, since the sequence of increasing initial iron core radius is the same as increasing Fe core mass, \SiIII--\SiII--\SiI--\Template\ (Figure \ref{fig:entroRShell}(a)). This is explained by the velocity of the collapsing material ahead of the shock. The \SiIII\ model has a significantly smaller infall velocity for the outer Fe core and Si shell at bounce (Figure \ref{fig:uc}). Thus, although the \SiIII\ model has the least \emph{massive} iron core and initially smallest Fe/Si boundary \emph{radius}, the slower collapsing velocity of the material in this region for this model compared to other models, leads to a change in the sequence in \emph{radius} of the Fe/Si boundary at the time the shock reaches the Fe/Si boundary (Figure \ref{fig:entroRShell}(b)) from an initially increasing radius sequence following \SiIII--\SiII--\SiI--\Template\ to \SiII--\SiIII--\SiI--\Template. This directly changes the $t_{\rm pb, Fe/Si}$ sequence observed in our simulations, and thus the shock revival time.

\subsection{Heating, Accretion, Multi-D Effects, and the Explosion Energy}\label{subsec:Multi-D}
After the shock has been revived, strong fluctuations after 0.10 s post-bounce in the neutrino heating rate (Figure \ref{fig:Heating}) indicate the development of convection. In most multi-D supernova simulations that have been done before \citep[e.g.][]{Mull15,BrLeHi16,VaBuRa19,BrSiLe23,ChLeHi26}, the neutrino heating rate between 0.1 and 0.5 s post-bounce dominates the energy input that energizes the supernova. From this phase onward, the shock and the post-shock region become highly asymmetric due to neutrino-driven convection and are dominated by multi-D effects. 

\begin{figure*}
    \gridline{
      \fig{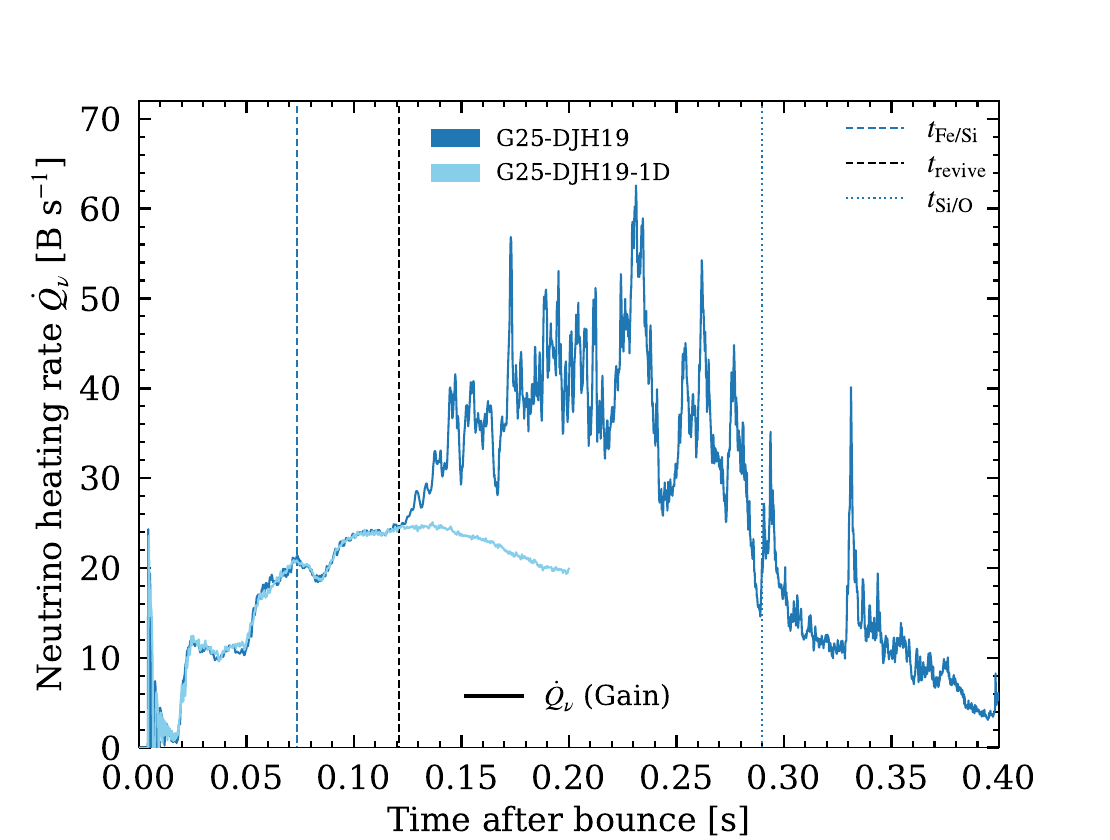}{\columnwidth}{(a) \Template}
      \fig{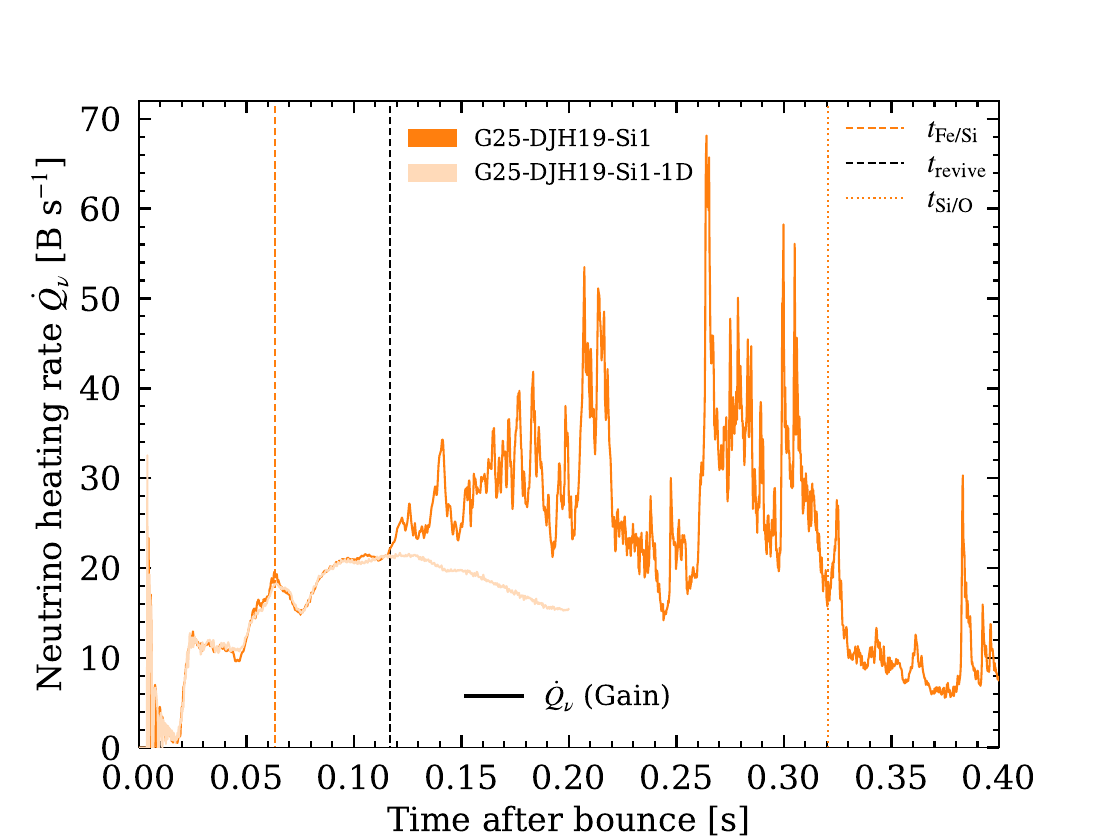}{\columnwidth}{(b) \SiI}
    }
    \gridline{
      \fig{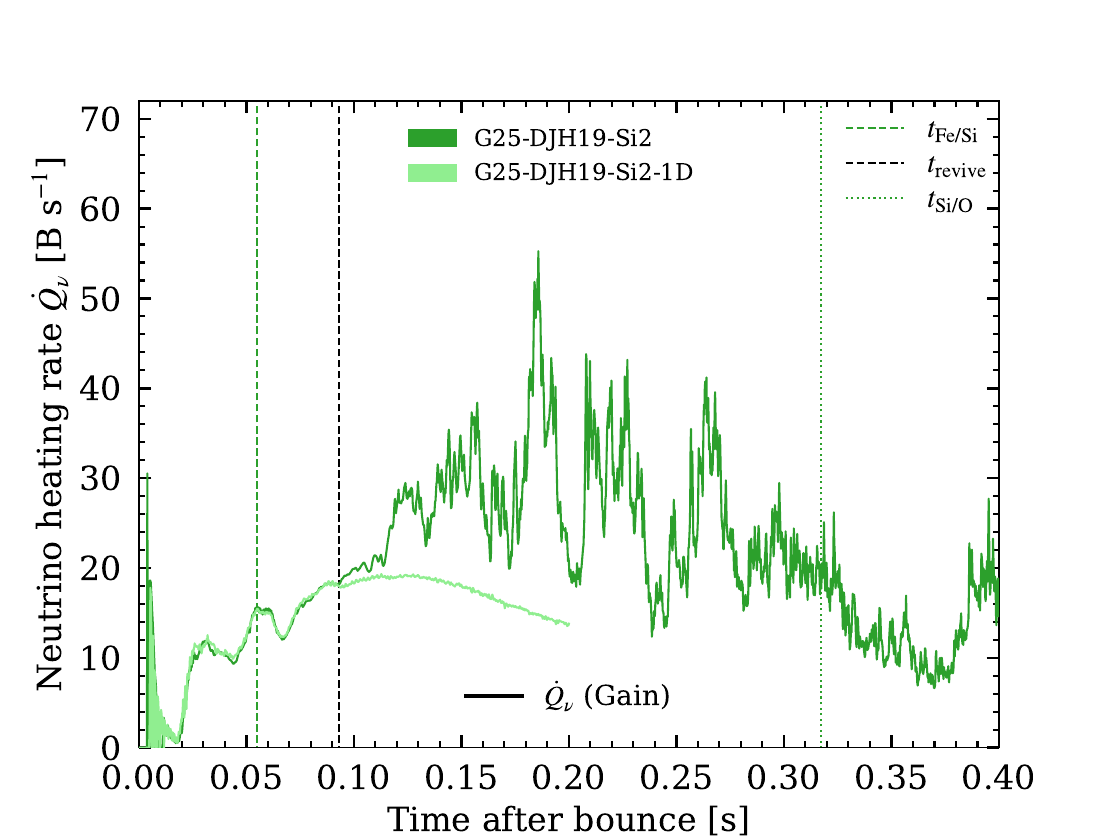}{\columnwidth}{(c) \SiII} 
      \fig{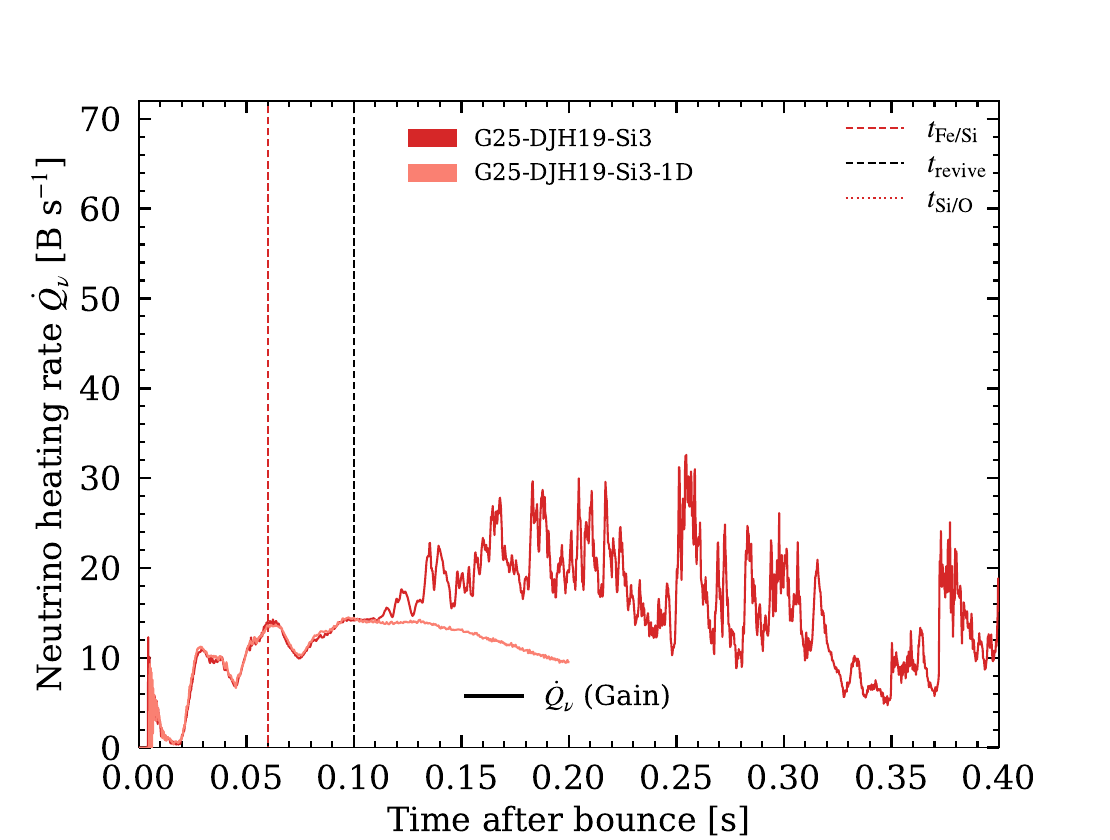}{\columnwidth}{(d) \SiIII}
    }  
 	\caption{Comparison of neutrino heating rates for 1D and 2D simulations from all four progenitors. Vertical black dashed line represents time of the shock revival. Colored dashed and dotted lines represent the times of shock crossing the Fe/Si and Si/O boundaries (Table \ref{tab:simulation}).}
 	\label{fig:1D}
\end{figure*}

To isolate when multi-D effects became dominant and how they affect the explosion, 1D simulations for all four of our simulations are compared up to 200 ms post-bounce. The resulting neutrino heating rates are shown in Figure \ref{fig:1D} together with their 2D counterparts. There is a clear coincidence between $t_{\rm revive}$ (black dashed lines in Figure \ref{fig:1D}), and the time at which the 1D and 2D models diverge in the neutrino heating rate. This demonstrates the importance of multi-D effects, specifically, the convection-aided neutrino heating, on the shock revival. The local maximum in the neutrino heating rate around 0.06~s post-bounce, noted in Section \ref{subsec:Fe/Si} for the 2D runs, is however nearly identical in the 1D models, proving that this feature is not intrinsically multidimensional and not driven by convection. As expected, the shock does not get revived in 1D \citep{LiMeMe03,ThBuPi03}.
Clearly, convection is essential for the shock to be revived for all of our 25 \msun\ models, consistent with previous findings \citep[e.g.,][]{FoScJa06,MuDoBu13,AbOtRa15,RaOtAb16}. 

\begin{figure}

    \fig{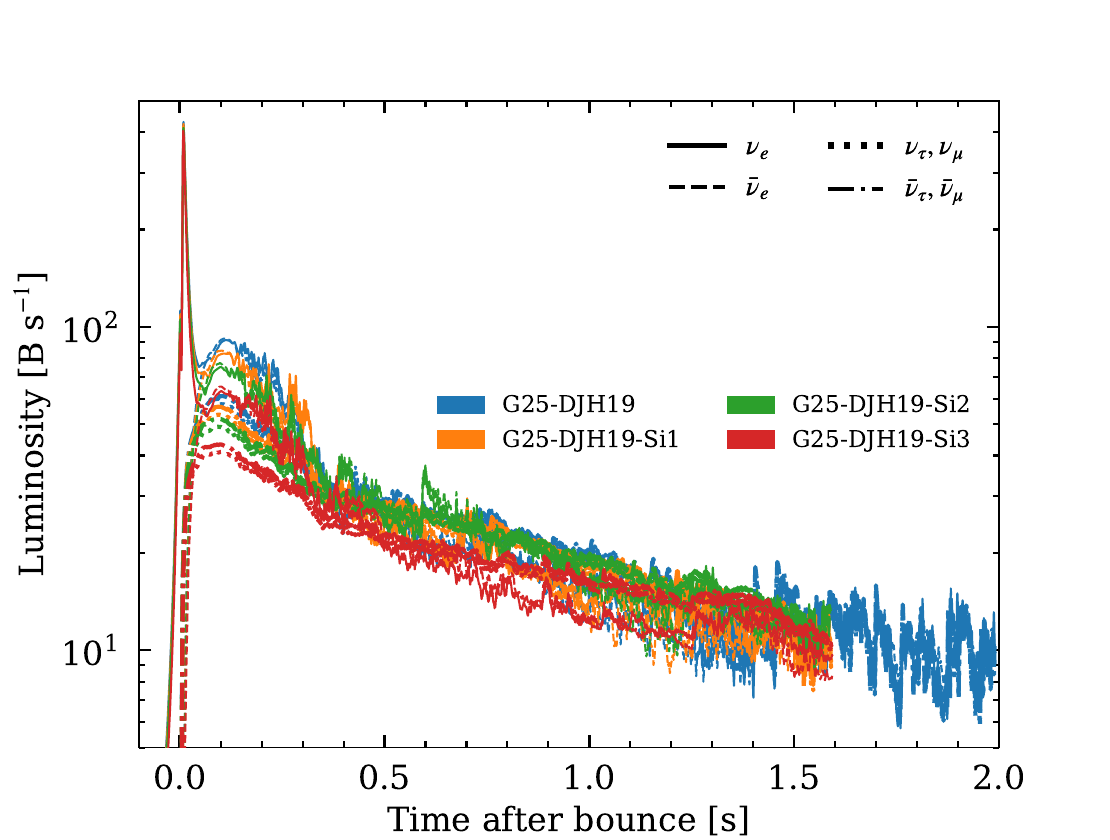}{\columnwidth}{(a)}
    \fig{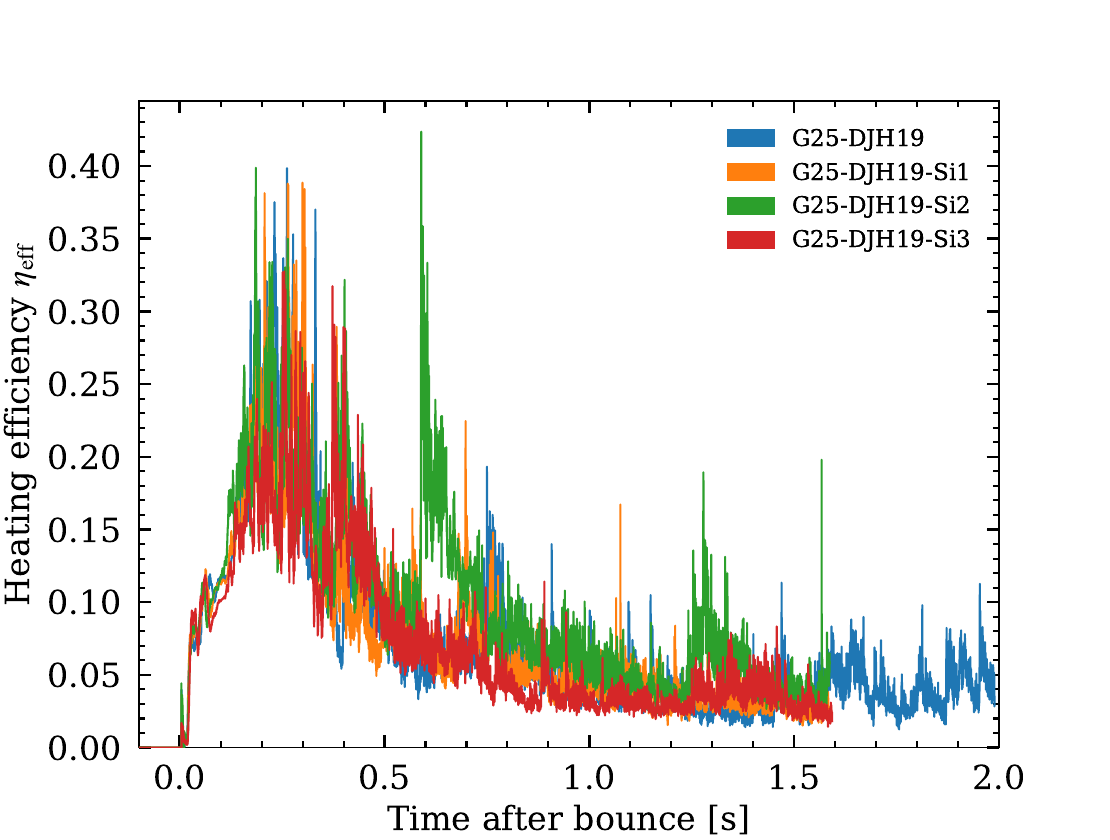}{\columnwidth}{(b)}

 	\caption{Neutrino luminosity at 500 km (a), where the solid lines are \nue, dashed lines \nuebar, dotted lines \numt, and dotted-dashed lines are \numtbar; and Neutrino heating efficiency (b) for all models.}
 	\label{fig:luminEff}
\end{figure}

From Figure \ref{fig:luminEff}(a), the neutrino luminosity, $L_{\nu}$, in the initial 0.25 s post-bounce generally follows a decreasing sequence: \Template--\SiI--\SiII--\SiIII, which is the trend we found for the PNS mass in Section \ref{subsec:PNS}. The neutrino luminosity should have contributions from both the PNS cooling ($L_{\rm cool}$) and more recent accretion ($L_{\rm accretion}$), both of which are affected by the mass of the PNS. The more massive the PNS is, the larger the gravitational binding energy, and hence the larger the store of neutrino energy to be radiated from the inner PNS. Due to the larger negative gravitational potential at the PNS surface, the accreting material will also release more energy as neutrinos when accreting on a more massive PNS. Though affected by the progenitor's density structure, the shock strength and accretion's intrinsic multi-D features, the connection between the PNS mass sequence and the neutrino luminosity sequence remains clear. The neutrino heating rate, $\dot{Q}_{\nu}$, also shows the same sequence (Figure \ref{fig:Heating}), due to the dominance of the luminosity difference during this phase over the smaller differences in neutrino heating efficiency
\begin{equation}
  \eta_{\rm eff} = \frac{\dot{Q}_{\nu}}{L_{\nu_e} + L_{\bar{\nu}_e}}
\end{equation}
in the initial 0.25 s post-bounce (Figure \ref{fig:luminEff}(b)). 

\begin{figure}
 	\fig{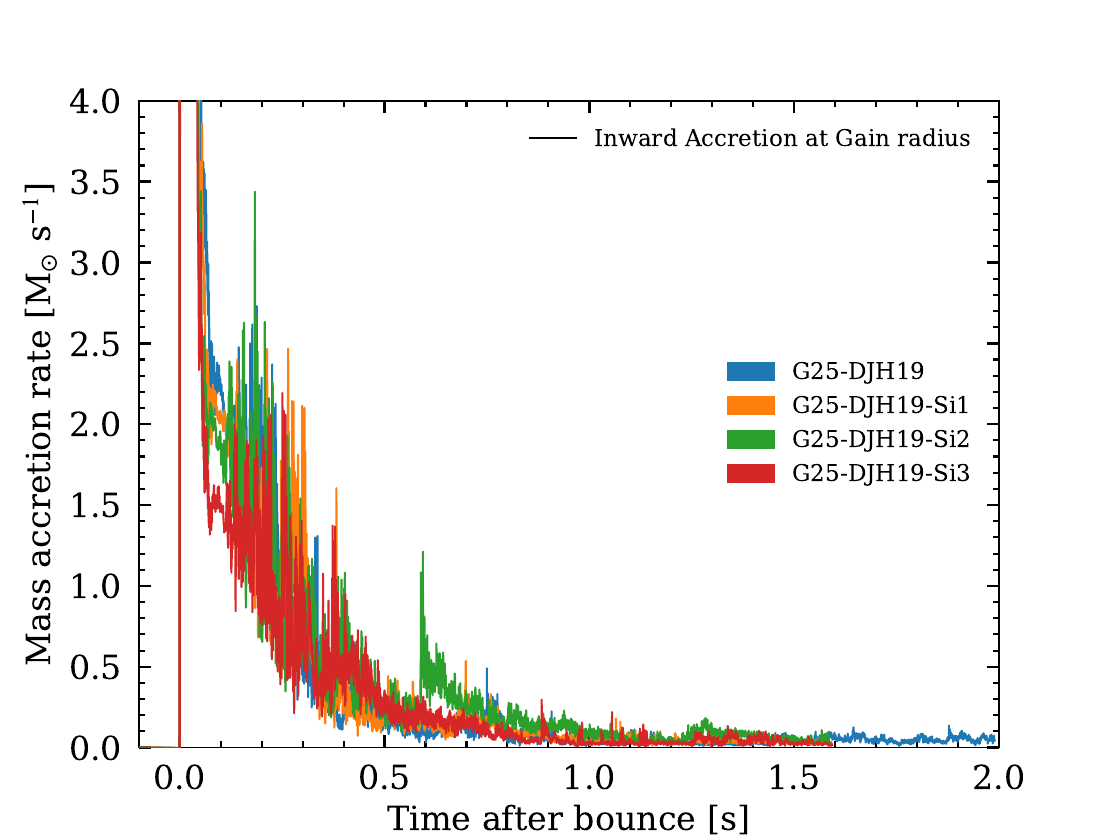}{\columnwidth}{}
 	\caption{Evolution of the inward mass accretion rate at the gain radius.}
 	\label{fig:Accrete}
\end{figure}

After the initial 0.25 s post-bounce, the neutrino heating rate no longer follows a consistent order for our models, nor does the neutrino luminosity. The features become generally highly stochastic, showing the dominance of accretion mediated by multi-D fluid flows. There are several particularly strong features showing as peaks in neutrino heating efficiency (Figure \ref{fig:luminEff}(b)), e.g., the giant peak at $t_{\rm pb}\sim$ 0.6~s for the \SiII\ model, as well as smaller peaks in \SiII\ at $t_{\rm pb}\sim$ 1.3~s, and in \Template\ at $t_{\rm pb}\sim$ 0.7~s post-bounce. These peaks also correspond to the weaker peaks in neutrino luminosity (Figure \ref{fig:luminEff}(a)) and the neutrino heating rate (Figure \ref{fig:Heating}). By looking at the evolution of the accretion rate (Figure \ref{fig:Accrete}), which shows the inward accretion at the gain radius, defined as the radius closest to the shock where the neutrino heating rate is equal to the cooling rate, the same time sequence of peaks shows that these peaks are associated with accretion events.

\begin{figure}
    \fig{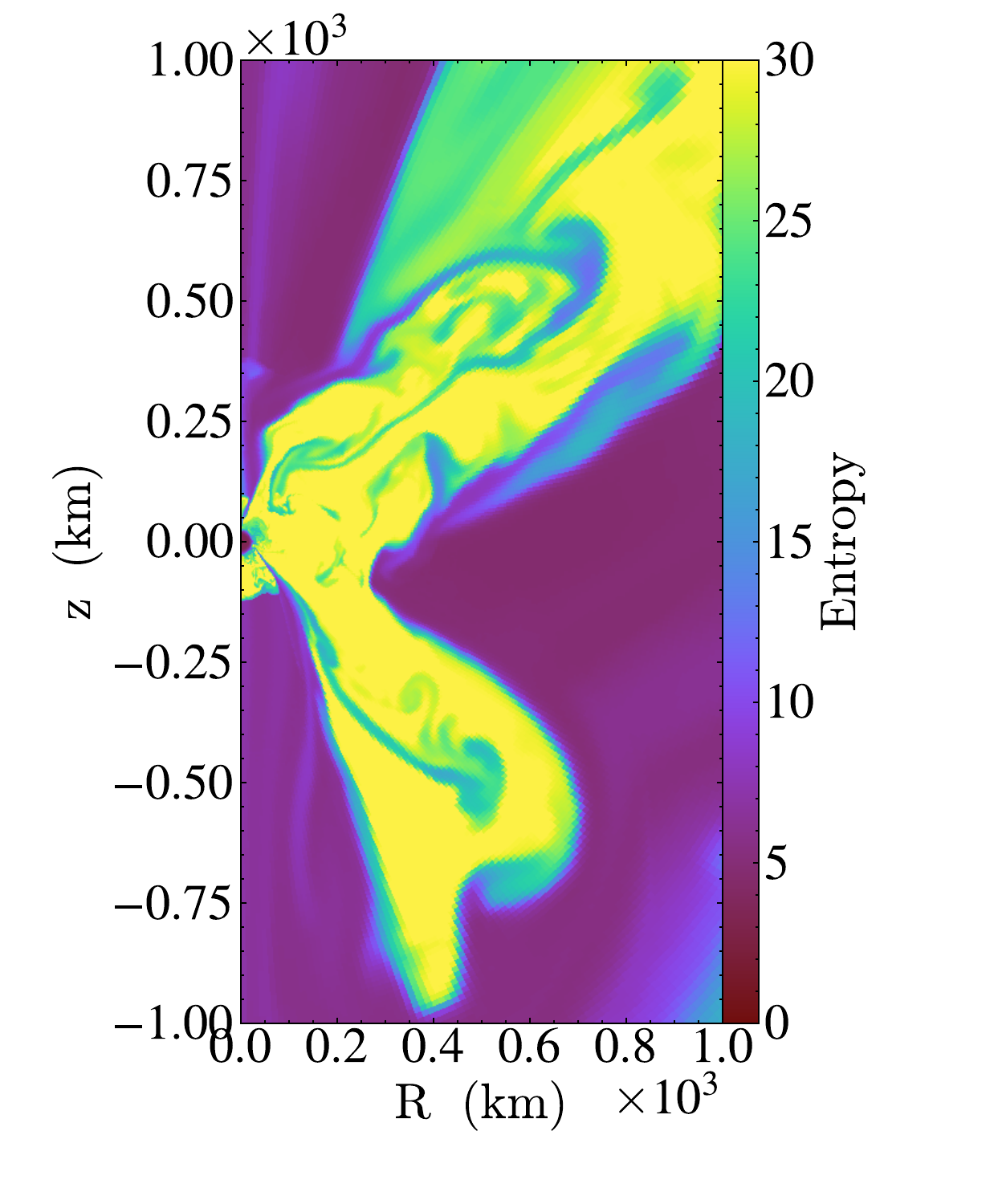}{0.49\columnwidth}{(a) 0.58~s} 
    \fig{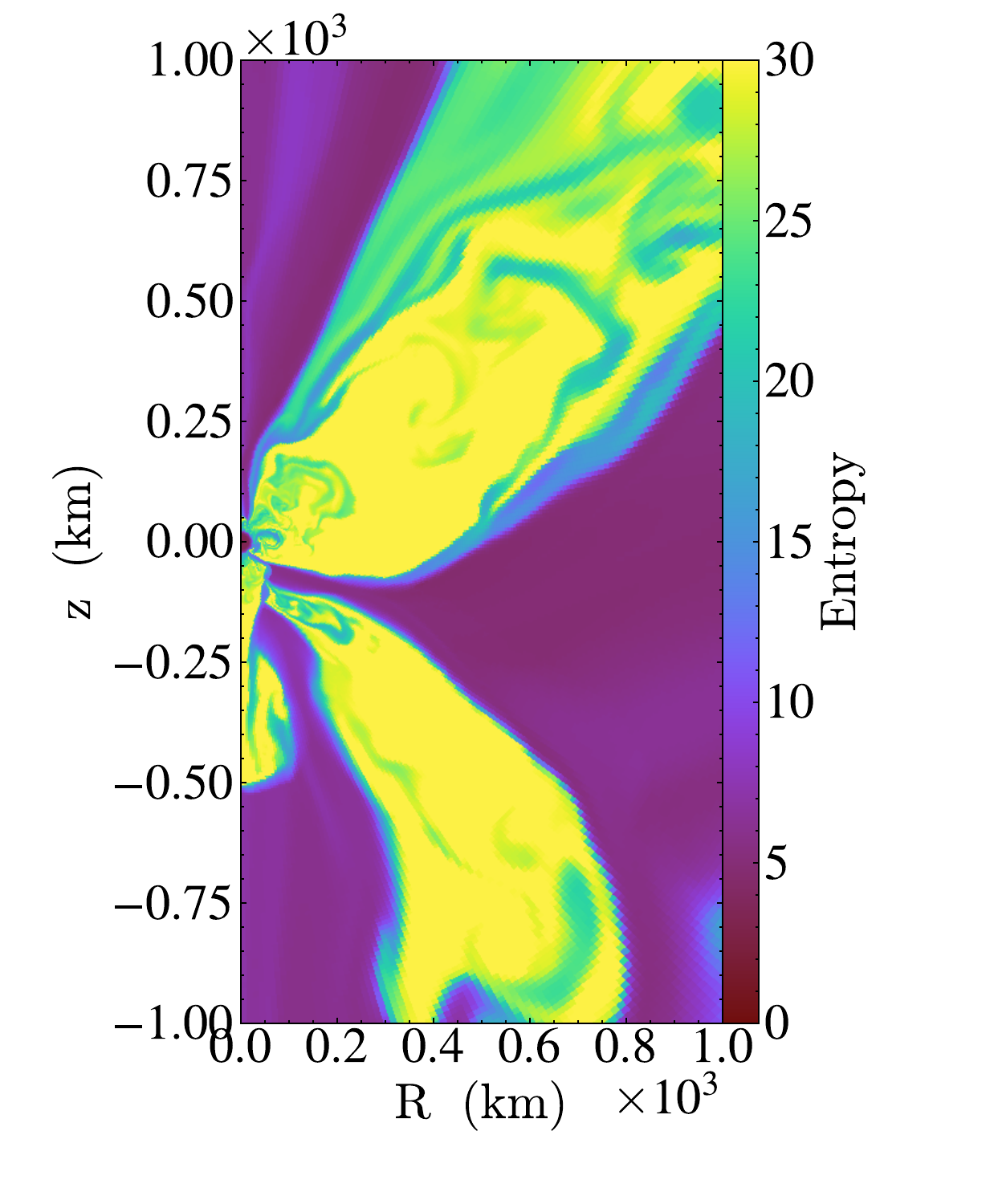}{0.49\columnwidth}{(b) 0.60~s}
 	\caption{2D entropy plot for the inner 1000 km of the \SiII\ model at (a) 0.58~s and (b) 0.60~s post-bounce.}
 	\label{fig:Si2EntropySlices}
\end{figure}

To illustrate the cause of the largest feature at 0.6~s post-bounce for the \SiII\ model, a simple line plot cannot fully capture the multi-D effects like accretion. The 2D entropy plot for the \SiII\ model, Figure \ref{fig:Si2EntropySlices}, shows the convective accretion pattern before and just after the accretion event occurs. Over 20 ms, the cutoff accretion flow that contains the infalling material with lower entropy near the equator forms a stream that penetrates to the PNS and significantly changes the accretion pattern. The huge accretion rate increase around 0.6 s for the \SiII\ accounts for the increase in both neutrino luminosity and neutrino heating efficiency. The larger amplification of the heating efficiency, compared to the luminosity, shows that the enhancement of the neutrino heating rate is due to more accreting low-entropy material that can be effectively heated, rather than from more neutrinos produced by the accretion event here. 

In multi-D simulations, when and where these plumes and accretion streams occur is highly stochastic \citep[e.g., see][for more discussion]{ChLeHi26}. Like the accretion stream at 0.6 s in \SiII, they can change the physical properties of the explosion significantly, for example, the explosion energy and the final geometry of the ejecta. 

\begin{figure}[htbp]
 	\fig{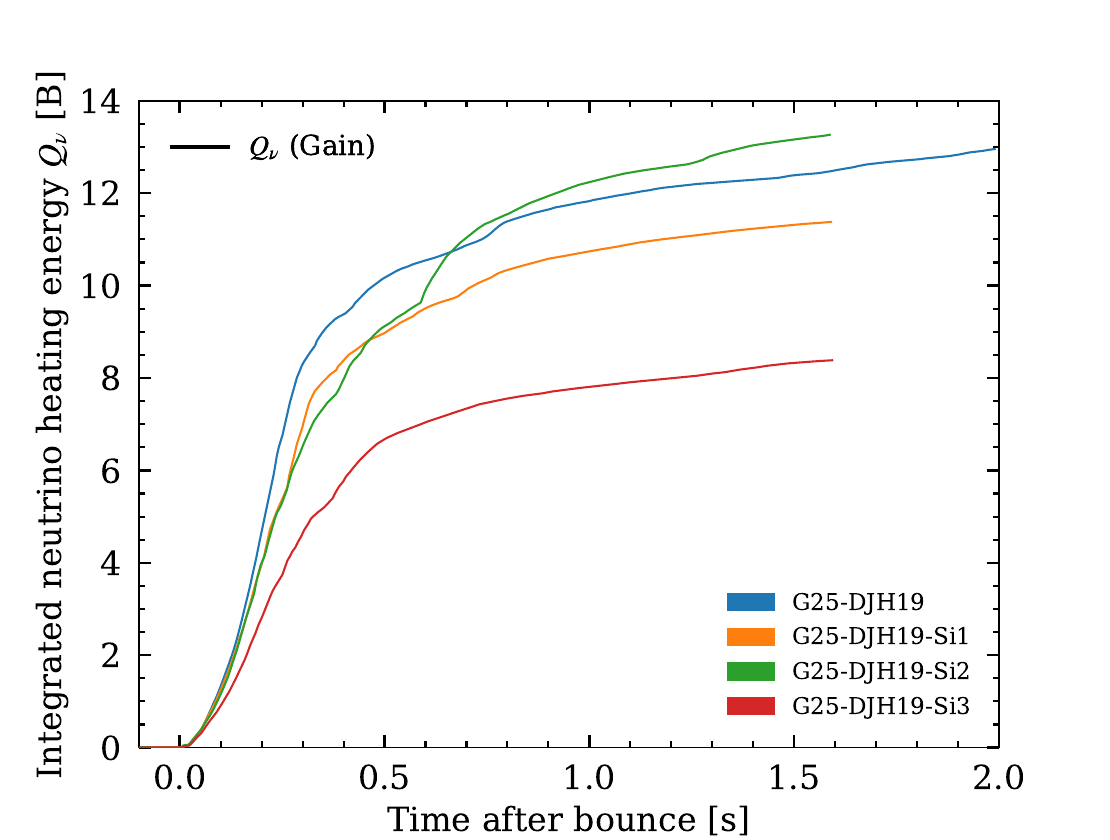}{\columnwidth}{} 

 	\caption{Cumulative neutrino heating energy from bounce in the gain region.}
 	\label{fig:IntHeating}
\end{figure}

The integrated neutrino heating energy (Figure \ref{fig:IntHeating}) at the early phase (\tpb\ \textless \ 0.3 s) shows a similar pattern as the available energy from the release of the gravitational mass of the PNS discussed in Section \ref{subsec:PNS}. At later times, Figure \ref{fig:IntHeating} demonstrates that the accretion event that happened around 0.6 s post-bounce led to a significant jump in the total heating energy for the \SiII\ model, and further led to the jump in the diagnostic energy evolution (Figure \ref{fig:EnergyMass}). We can infer that the rapid rise of the energy for the \SiII\ model, after 0.6 s post-bounce, is associated with the increase of the neutrino heating by the accretion event that happened at this time, leading to the largest \Ediag\ and \Ediagov\ of all of our 25~\msun\ simulations. There are several other rapid rises in the energy curves, such as the one at around 0.7 s post-bounce for the \Template\ model, which can also be explained by the same scenario. 

\begin{figure}[htbp]
 	\fig{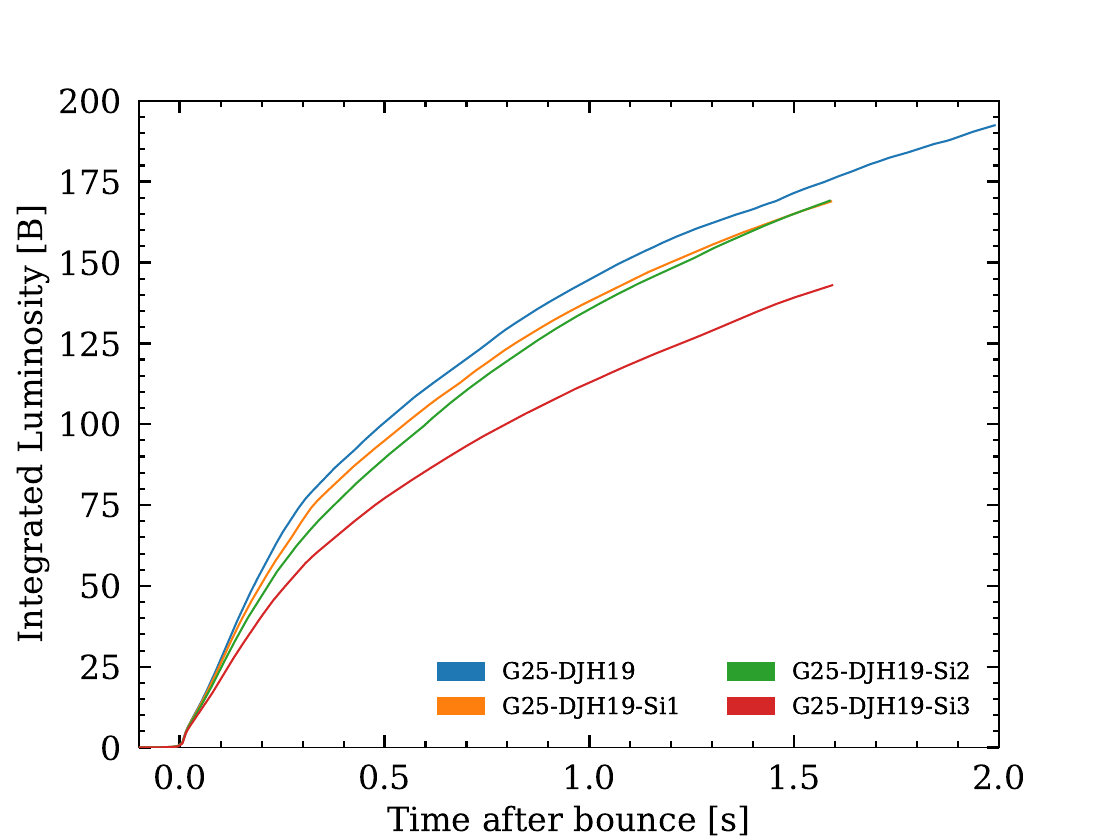}{\columnwidth}{} 

 	\caption{Cumulative neutrino luminosity from bounce at 500~km summed over all neutrino flavors.}
 	\label{fig:IntLumin}
\end{figure}

Like the energy that goes into the ejecta, the integrated neutrino luminosity $L_{\nu}$  (Figure \ref{fig:IntLumin}) initially follows the energy source, which corresponds to the PNS masses. However, the \SiII\ model eventually has a larger integrated luminosity than \SiI, despite the lower PNS mass compared to the \SiI\ model. By comparing the mass difference between $M_{\rm Fe}^{\rm psn}$ and $M_{\rm PNS}$ at the end of the simulations, we see that the PNS mass difference between \SiI\ and \SiII\ (0.03 \msun) is smaller than the mass difference between $M_{\rm Fe}^{\rm psn}$ (0.07 \msun). Taken together with the accretion rate (Figure \ref{fig:Accrete}), they reveal that the \SiII\ model has a higher accretion mass onto the PNS, which leads to a stronger energy source: the output energy from the neutrinos.

Within the context of this set of models, we understand the stochasticity in the energy evolution of these models from their intrinsic multi-physics contributions. The rate of neutrino cooling, the geometric evolution of the accretion flow, and the difference in the gravitational potential in different models, even though they have the same ZAMS mass, affect the energy evolution. The multi-D accretion events that happened later are strong enough to alter the neutrino heating pattern, thus affecting the final energies we observe.

\subsection{Behavior of the Shock at the Si/O Boundary}\label{subsec:SiO}

\begin{figure}
 	\fig{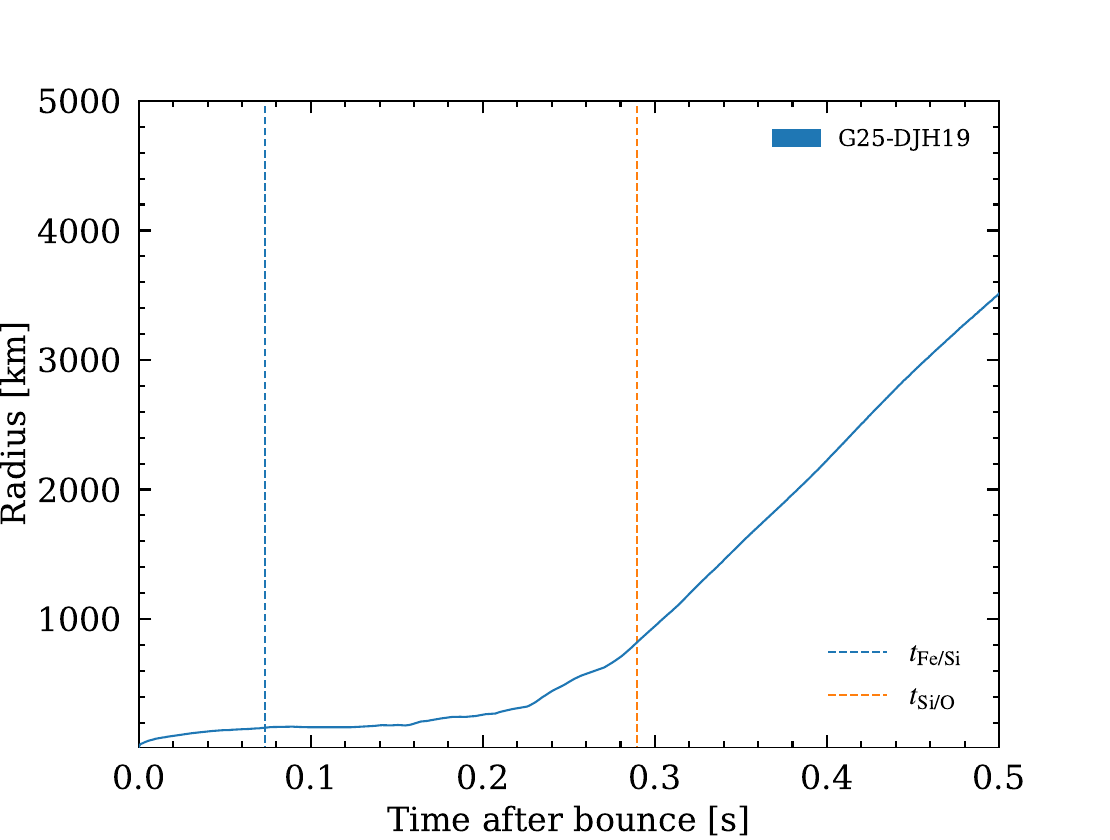}{\columnwidth}{}

 	\caption{Shock radius evolution during the initial 0.5 s post-bounce for the \Template\ model plotted with a linear radius.}
 	\label{fig:SiOradius}
\end{figure}

In previous sections, we discuss the physical properties relevant to the progenitor's iron core, Fe/Si boundary, and the shock revival. Shock revival in our model, in principle, could also be affected by other conditions, like density features in the progenitor and the photodisintegration rate. Shock revival for different supernovae has been attributed to different physical processes \citep[e.g.][]{Mezz05,BlMe06,Jank12,BrLeHi16}. One example is the Si/O boundary and its potential association with the shock behavior. For some supernova models, the density drop at the Si/O boundary has triggered the revival of the shock \citep{WaVaBu22,BoRoLi23,BrSiLe23}. Here we examine the physical properties at this boundary and the shock behavior in these models. The \Template\ and \SiI\ progenitors have density jumps at the Si/O boundary before the shock reaches the boundary, while the \SiII\ and \SiIII\ lack this density feature at the boundary due to enhanced boundary mixing in these progenitors. However, all of our models were revived before their shocks reached the Si/O boundary. We did not see the shock accelerate significantly at the Si/O boundary in any of our models (e.g., See the shock radius in Figure \ref{fig:SiOradius} or the shock velocity in Figure \ref{fig:Velocity} for the \Template\ model, which had the most significant density jump). Thus, the Si/O boundary does not make a significant contribution to shock revival or shock acceleration in our four simulations. 


\begin{figure}

    \fig{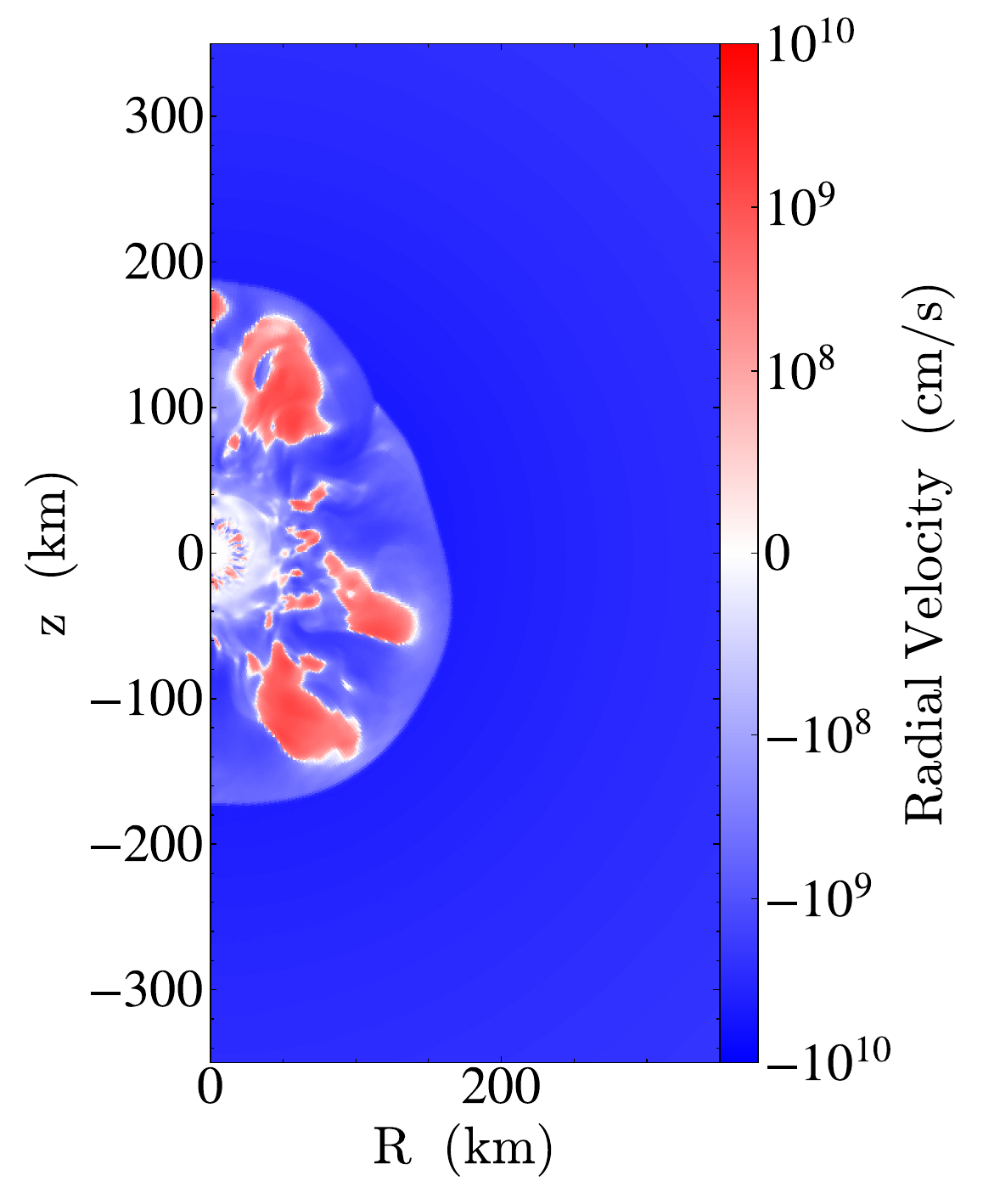}{0.49\columnwidth}{(a)} 
    \fig{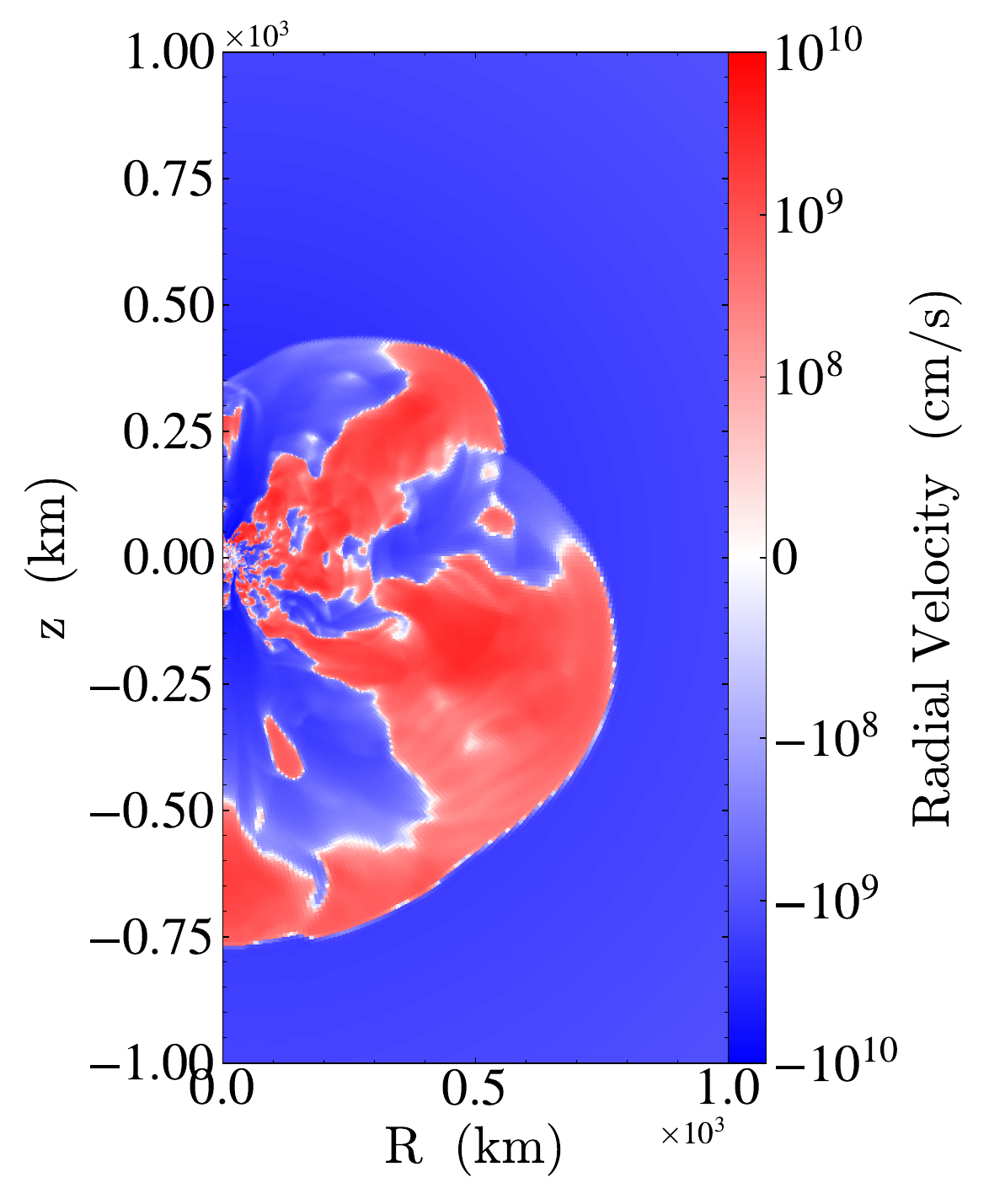}{0.49\columnwidth}{(b)}

 	\caption{2D pseudocolor plots of the radial velocity for the \Template\ simulation at $t_\text{revive} + 10$ ms and $t_\text{Si/O} - 10$ ms.}
 	\label{fig:Si0vrSlices}
\end{figure}

The shock revival criterion mentioned in Section \ref{subsec:Fe/Si} is defined as the shock radius starting to increase, i.e., transitioning from the \emph{standing} phase to the \emph{expanding} phase, because the shock velocity $v_{\rm shock} > 0$ ends the stalled shock phase. However, we can also define the shock as an \emph{accretion} shock if the velocity of the material just behind the shock is negative. When the material behind the shock has a positive radial velocity, i.e., $v_{r,\rm postshock} > 0$, the shock is no longer an accretion shock; instead, we would call this phase of the shock a \emph{dynamic} shock. An example of the different shock phases is shown as the 2D slices of the radial velocity distribution in Figure \ref{fig:Si0vrSlices}. At $t_{\rm revive} +10$~ms (Figure \ref{fig:Si0vrSlices}(a)), the shock is no longer stalled, but most of the matter behind the shock continues to fall inward, marking this as an accretion shock. By $t_{\rm Si/O} - 10$~ms (Figure \ref{fig:Si0vrSlices}(b)), the shock has strengthened sufficiently to drive most material outward, becoming a dynamic shock.
 
By comparing the timing, all four simulations show that the material behind the shock starts to gain positive radial velocities after shock revival when the shock is still in the Si layer. Although a noticeable amount of the material behind the shock has gained positive radial velocity before the shock gets to the Si/O boundary, the percentage of the material behind the shock that has positive velocity continues to grow after the shock crosses the Si/O boundary. The transition from an expanding accretion shock to an expanding, dynamic shock is a long-lasting process that crossed the Si and O shells for these models.

Compared to Figure \ref{fig:1D}, although there is no abrupt change in shock behavior at the Si/O boundary, in all four models, the neutrino heating rate dropped significantly because the accretion rate drops during this time (Figure \ref{fig:Accrete}) as the shock gradually transitions from an accretion shock to a dynamic shock. The same drop occurs even in the \SiIII\ model despite the absence of a neon-deficient O shell, as a result of the strongest CBM effects.

\section{Conclusions}\label{sec:conclusion}

In this paper, we present four 2D \chimera\ supernova simulations for the initial 1.6--2.0~s post-bounce of four 25~\msun\ progenitors, which are only differ in the boundary mixing the Si burning phase. Comparing these four simulations results in a quantitative examination of the impact of stellar structure that is independent of stellar mass. Our results show that the explosions of these identical mass progenitors can be significantly different, reflected by differences in basic properties like the mass of the neutron star, the time of shock revival, and the explosion energy. 

The varied masses of the PNS follow the same sequence, and in rough proportionality to, the masses of the progenitors' iron cores, which are correlated with the Si-shell-burning time during the progenitor's evolution. This suggests a stronger correlation between the PNS mass and the iron core mass, than with the star's ZAMS mass.

The timing of shock revival for these models shows a consistent sequence with the time the shock crosses the boundary between the iron core and the silicon shell.
While portions of the heating region are convectively unstable prior to the shock exiting the Fe core, this passage extends the unstable region out to the shock.
This allows convective plumes, originating near the gain radius, to reach the shock surface and push the shock outward.
In these models, it takes $\approx$40~ms for convection to become strong enough to affect the mean shock radius.
The consistent entropy--neutrino heating pattern that changes as the shock crosses the Fe/Si boundary explains this connection between the physical properties of the progenitor at this boundary, shock revival, and the convection-aided main neutrino heating phase. The causal chain progresses as follows:
\begin{enumerate}
\item High entropy in the Si-burning regions leads to abundance changes, i.e., more free nucleons and $\alpha$ particles after the shock crosses the Fe/Si boundary, boosting the neutrino heating and forming an enhanced neutrino heating region behind the shock. 
\item The negative entropy gradient initially formed at the Fe/Si boundary is further enhanced by the heating process and becomes steeper.
\item After the steep negative entropy gradient seeds convection, convection further enhances the neutrino heating rate, and revives the shock (Figure \ref{fig:1D}). 
\end{enumerate}

Inherently, multi-dimensional processes, especially the interplay between convection and accretion, are essential to determine the final fate and properties of the explosion. We are reminded that convection, seeded by the shock crossing the Fe/Si boundary, is essential for a successful explosion of these 25 \msun\ models by the divergence between 1D and 2D models at this time. We also find that stochastic events, like accretion streams, alter the neutrino heating, further affecting the overall evolution of the energy and obscuring the connection between stellar structure and explosion phases.

Our results agree with conclusions from previous work \citep[e.g.][]{SuWoHe18, BrSiLe23} on similar mass progenitors: the supernova explosion properties are not solely determined by the ZAMS mass of the progenitor and highly depend on progenitor's late-time evolution. However, an important result here is identifying in detail the connections between the progenitor structure, especially the iron core mass and the physical properties at the Fe/Si boundary, with the explosion development. While the Si/O boundary has shown a significant contribution to shock revival in some previous studies, in our four simulations, there is no strong evidence of a Si/O boundary connection with shock revival or acceleration. However, the transition from an accretion shock to an expanding dynamic shock, in these simulations, continues in the Si and O shells, and we find that the neutrino heating rate drops throughout this process. The detailed physical processes' contributions to the shock dynamics and their connection with other progenitor properties need further investigation across a wider range of models.

Our simulation results of these progenitors also reinforce the intrinsically non-linear and stochastic nature of the supernova, even though these models have a relatively clear difference in progenitors due to the CBM being changed only at the final burning phase of the star. At 1.6 s post-bounce, the end of the simulation, the \SiII\ model has the largest energy, represented by both \Ediag and \Ediagov, which can be attributed to the relative stochastic accretion events that contributed to the neutrino heating rate. Overall, the energy evolution reflects the cumulative outcome of multiple physical processes like neutrino heating, accretion, and the difference in gravitational potentials, showing the non-linear and potentially stochastic nature of the supernova explosion.

\begin{acknowledgments}

This research was supported by the U.S. Department of Energy, Offices of Nuclear Physics and the US National Science Foundation, NSF AST-2606205.  Past development of \chimera\ has also been supported by the NASA Astrophysics Theory Program (grant NNH11AQ72I);  and the National Science Foundation PetaApps Program (grants  OCI-0749242, OCI-0749204, and OCI-0749248), Nuclear Theory Program (PHY-2309988, PHY-1913531, PHY-1516197) and Stellar Astronomy and Astrophysics program AST-1716134, AST-0653376).
This research used resources of the National Energy Research Scientific Computing Center (NERSC), a U.S. Department of Energy Office of Science User Facility located at Lawrence Berkeley National Laboratory, operated under Contract No. DE-AC02-05CH11231.
Research at Oak Ridge National Laboratory is supported under Contract No. DE-AC05-00OR22725 from the Office of Science of the U.S. Department of Energy to UT-Battelle, LLC.
\end{acknowledgments}

%
\facilities{NERSC}

\software{matplotlib \citep{hunter2007},  
          \chimera\ \citep{BrBlHi20}, 
          yt \citep{Turk2011} 
         }







\bibliography{G25,apj-jour,add_journals,astro,new,G25_astro_group}
\bibliographystyle{aasjournalv7}



\end{document}